%% file: main.tex
\documentclass[a4paper,onecolumn,10pt]{quantumarticle}
\pdfoutput=1
\usepackage[utf8]{inputenc}
\usepackage[english]{babel}
\usepackage[T1]{fontenc}
\usepackage{amsmath}
\usepackage{amssymb}
\usepackage{hyperref}
\usepackage{enumitem}
\usepackage[numbers,sort&compress]{natbib}
\usepackage{braket}
\usepackage{cleveref}
\crefname{appendix}{Appendix}{Appendices}
\Crefname{appendix}{Appendix}{Appendices}
\usepackage{xurl}

\usepackage[dvipsnames]{xcolor}
\usepackage{subcaption}
\usepackage{booktabs}
\usepackage{siunitx}
\usepackage{tabularray}
\usepackage{algpseudocode}
\usepackage{algorithm}

\DeclareMathOperator{\wt}{wt}
\DeclareMathOperator{\Aut}{Aut}
\DeclareMathOperator{\GL}{GL}
\newcommand{\F}{\mathbb F_2}
\newcommand{\rank}{\operatorname{rank}}
\newcommand{\supp}{\operatorname{supp}}
\newcommand{\Sp}{\operatorname{Sp}}
\newcommand{\id}{\mathrm{id}}
\newcommand{\autkitRepo}{\url{https://github.com/StergiosKou/autkit}}

\begin{document}
\author[edin,eq]{Stergios Koutsioumpas}
\email{s.koutsioump@gmail.com}

\author[ucl,eq]{Mark Webster}
\email{mark.acacia@gmail.com}

\affiliation[edin]{School of Informatics, The University of Edinburgh, United Kingdom}
\affiliation[ucl]{Department of Physics \& Astronomy, University College London, London, WC1E 6BT, United Kingdom}
\affiliation[eq]{These authors contributed equally to this work.}

\title{Automorphism Finding and Logical Clifford Analysis for Quantum and Classical Codes}
\maketitle
\begin{abstract}
Code automorphisms have important applications in cryptography, decoding and logical operations for quantum error-correcting codes.
Finding code automorphisms can be done using Leon's algorithm or by mapping to a graph automorphism problem.
Both approaches require generating codewords invariant under every automorphism such as complete classes of low-weight codewords.
For general codes, existing methods for calculating automorphisms (such as Magma) involve the enumeration of all codewords, limiting them to relatively small codes.
We extend the range of codes where automorphism groups can be generated exactly by using the Brouwer--Zimmermann algorithm to generate weight classes.
For larger codes, we use heuristic methods based on the random information-set algorithm, complemented by the Lee--Brickell, Canteaut--Chabaud and Stern algorithms.
An important application of these methods is finding a generating set of low-weight detectors for a given detector error model, which we illustrate.
For quantum codes, analysis of the group of logical actions we can implement fault-tolerantly is an important problem.
Given a set of logical Clifford generators, we show how to compute the logical group order and test whether a desired logical Clifford is in the group using stabiliser-chain algorithms.
We also give computational methods for extracting fold-transversal gates from involutive automorphisms and determining the logical groups they generate.
We benchmark our methods using classical and quantum codes from codetables.de: for smaller codes where Magma gives a result, our results are fast and accurate, whilst allowing much larger codes to be analysed.
We then apply our methods to bivariate bicycle, quantum Tanner, QGPU and affine-permutation qLDPC code families.
In particular, for affine-permutation codes on up to 9216 qubits we show that the automorphism logical group is cyclic or dihedral, relate its generators to the defining affine maps, and obtain fold-extended logical Clifford groups of order exceeding $10^{57}$.
\end{abstract}

\section{Introduction}

An automorphism of a binary linear code is a permutation of its coordinates that maps the code to itself.
For a quantum stabiliser code, these correspond to qubit permutations and single-qubit Clifford operations that preserve the stabiliser up to signs~\cite{Calderbank_Rains_Shor_Sloane_1998,autQEC,fold_transversal}.
Code automorphisms on quantum codes apply a logical Clifford transformation and, depending on the device, may be fault-tolerant~\cite{autQEC,Grassl_Roetteler_2013, koh2026entanglinglogicalqubitsphysical}.
In practice, they can be implemented through software relabelling (introducing no physical two-qubit gates) or through physical routing, the fault propagation of which depends on the implementation. In a single fold layer of disjoint one- and two-qubit gates, a fault at one gate affects at most two qubits~\cite{fold_transversal}.
Automorphisms are also used in decoding, where a decoder is run on permuted copies of the syndrome~\cite{9492151,autDEC}, and in code-based cryptography, where easy-to-decode secret codes are hidden under permutations~\cite{McEliece} and modern signature schemes base their security directly on the hardness of code equivalence~\cite{less_is_more,code_equiv_survey}.

Computing the automorphism group of a code is hard in general.
Leon's partition backtrack algorithm~\cite{Leon_1982,leon1991} restricts the search using invariants.
Because automorphisms are weight-preserving, a complete class of codewords of the same weight is one such invariant~\cite{Magma,GAP4}.
A series of such classes which spans the code can be used to find the automorphism group by using graph-isomorphism packages such as nauty and Traces~\cite{MCKAY201494}.
However, enumerating weight classes by listing every codeword takes time exponential in the dimension of the code.

For stabiliser codes, earlier work derives logical Clifford actions and Pauli corrections from binary representations of code automorphisms~\cite{autQEC}. Together with fold-transversal constructions these extend the available low-overhead Clifford gates for many codes~\cite{moussa_transversal_2016,fold_transversal}. The resulting groups can be quite large, especially when combined with non-Clifford transversal gates~\cite{deger2026efficientlysimulablequantumcircuits,koh2026achievinglimitsautomorphismgates}. Logical Clifford compilation techniques seek a physical circuit realising a prescribed logical action~\cite{rengaswamyLogical}, but can fail to find a fault-tolerant or low-overhead realisation as part of the above group. Here we ask whether a given set of generators suffices to realise the target action.

The contributions of this work are as follows.
\begin{enumerate}[label=(\roman*)]
\item We use Brouwer--Zimmermann weight enumeration~\cite{Grassl_BZ,cannon_handbook_nodate} to certify invariant sets. When this is too costly, we evaluate a multi-hit stopping rule heuristic for information-set sampling (\Cref{sec:low_weight_codewords}).
\item We apply these methods to stabiliser codes through their two- and three-block binary representations, and we show how to determine the logical actions of the resulting automorphisms~\cite{autQEC} (\Cref{sec:QECC}).
\item We apply computational group theory methods of matrix-group stabiliser chains~\cite{matrixSchreier} to logical Paulis. This gives order and membership tests for subgroups of the Clifford group given a set of logical Clifford generators (\Cref{sec:QECC,sec:logical_subgroups,app:schreier_sims}). The method's complexity scales with the orbit sizes of the generators, which are small for all automorphism and fold-transversal gate groups we found in this work, but might also be of independent interest as it is applicable to more general Clifford synthesis and subgroup membership questions.
\item We show how fold-transversal gates arise from suitable involutive automorphisms~\cite{fold_transversal} (\Cref{sec:fold_gates}).
\item We benchmark our methods thoroughly on classical and quantum codes from codetables.de and compare processing time and group orders with Magma~\cite{Magma}.
\item We apply our methods to bivariate bicycle \cite{BB_IBM}, affine-permutation \cite{kasai_codes}, QGPU \cite{gu2026qgpuparallellogicquantum} and quantum Tanner \cite{quantum_tanner} qLDPC code families and show that they work on very large codes (\Cref{sec:examples}).
\item We apply the same search tools to detector bases and equivalence of detector error models used to simulate and decode noisy Clifford circuits (\Cref{sec:dem}).
\end{enumerate}
The methods are implemented in the open-source AutKit package, available at \autkitRepo.

\section{Background}\label{sec:background}
In this section we cover introductory material on binary linear codes and basic techniques for finding matrix and code automorphisms for them.
\subsection{Binary Linear Codes}\label{sec:classical_codes}
An $[n,k]$ binary linear code is defined by specifying a binary \textbf{generator matrix} $G$ of rank $k$ with $n$ columns. 
The \textbf{codewords} of a binary linear code, denoted $\braket{G}$, are the span of the generator matrix $G$ over addition modulo $2$.
We say that the code has \textbf{dimension} $k$ and there are $2^k$ distinct codewords.
When specifying a code, we do not require $G$ to have independent rows. If the rows are dependent, we say that the generator matrix is \textbf{over-complete}. We remove dependent rows before putting $G$ in systematic form.
Using Gaussian elimination on a set of $k$ linearly independent columns (an \textbf{information set}), a generator matrix of rank $k$ can be placed in \textbf{systematic form} $[I_k\mid A]$ up to a column permutation.

The \textbf{parity-check matrix} $H$ has rows spanning the kernel of $G$ so that $GH^T=0$ and is used to detect bit-flip errors.
The parity-check matrix has rank $n-k$.
The span of the parity-check matrix forms a binary linear code referred to as the \textbf{dual code}. 

\subsection{Automorphisms of Matrices and Tanner Graphs}\label{sec:GF2_matrix_auts}
A \textbf{matrix automorphism} of a binary matrix $G$ is a permutation of its columns that maps $G$ to itself up to a permutation of its rows; these form a group under composition denoted $\Aut(G)$.
Following~\cite{ZIVKOVIC2006310}, matrix automorphisms of a parity-check matrix $H$ can be found by mapping $H$ to a Tanner graph and searching for graph isomorphisms. 
The \textbf{Tanner graph} is a bi-coloured graph with two types of vertices --- \textbf{checks} which correspond to rows of the check matrix $H$ and \textbf{variables} which correspond to columns of the check matrix. 
There is an edge between a variable and a check if and only if the corresponding entry of $H$ is one. 

A \textbf{graph isomorphism} is a bijection between vertex sets preserving adjacency in both directions. An isomorphism from a graph to itself is an automorphism.
For coloured graphs, we require in addition that vertices of one colour can only be mapped to a vertex of the same colour.
For Tanner graphs, this ensures that checks map to checks and variables map to variables.

Determining graph isomorphisms has polynomial complexity for bounded-degree graphs \cite{graph_iso_bounded} which makes this method particularly useful for low-density parity-check (LDPC) code families which have bounded check and variable degrees \cite{gallagher_ldpc}.
For general $N$-vertex graphs, graph isomorphism can be decided in quasi-polynomial time $\exp((\log N)^{O(1)})$~\cite{graph_iso_quasi_polynomial}.
There are a number of open-source packages for computing graph isomorphisms which work well even for large graphs (e.g.\ Bliss and nauty \cite{Bliss1,Bliss2,MCKAY201494}).
The output of such packages is generally a list of permutations which generate the automorphism group and the order of the automorphism group.

\subsection{Code Automorphisms}\label{sec:code_auts}
An automorphism of a binary linear code is a permutation of the columns which results in a permutation of the codewords.
Calculating code automorphisms is closely related to the linear code equivalence (LCE) problem --- that is, determining whether two codes are equivalent up to permutations \cite{code_equiv_survey}.
Whilst the hardness of LCE for binary linear codes is an open problem \cite{code_equiv_complexity}, the best-known bound on computational complexity is $(2+o(1))^n$ where $n$ is the code length \cite{babai_code_equiv}.
Various cryptographic constructions are based on the difficulty of LCE, particularly over larger alphabets~\cite{sendrier_crypto,less_is_more,Barenghi03042022,vole,blind_sig,hollow_lwe,SPECK}, while code equivalence and automorphism structure are also exploited in cryptanalysis~\cite{cryptanalysis}.

The group of code automorphisms $\Aut(\braket{G})$ can be calculated by constructing a matrix whose rows are the $2^k$ codewords then finding the automorphisms of the matrix.
The exponential scaling of this method motivates finding special cases where enumerating all codewords is not required or where codewords can be sampled using heuristic methods.

\subsection{Basic Techniques for Reducing Computational Complexity}\label{sec:basic_techniques}
Basic methods for reducing the computational complexity of finding code automorphisms include splitting codes into direct sums, finding automorphisms of the dual code if it has lower dimension, and using the hull (the intersection of the code and its dual).

The codewords of the direct sum $\braket{G_1} 
\oplus \braket{G_2}$ are of form $(\mathbf{v}_1|\mathbf{v}_2)$ where $\mathbf{v}_i \in \braket{G_i}$. 
The dimension of the resulting code is the sum of the dimensions of $\braket{G_1}$ and $\braket{G_2}$. 
Up to a permutation of coordinates, any binary linear code can be expressed uniquely as a direct sum of indecomposable codes $\braket{G} = \bigoplus_i\braket{G_i}$, as shown in~\cite{direct_sum}.
Some of the components may be isomorphic to each other, and we group the components by isomorphism class. 
For an isomorphism class $c$ with multiplicity $t_c$ and automorphism group $A_c$, swaps between isomorphic components and arbitrary choices of automorphisms within components are automorphisms of the parent code. 
Hence, the parent automorphism group is the product of wreath products $\Aut(\braket{G}) \cong \prod_c A_c \wr S_{t_c}$ with order $|\Aut(\braket{G})| =\prod_c t_c!|A_c|^{t_c}$.

A column permutation is an automorphism of the code if and only if it is an automorphism of the dual code \cite{Leon_1982} so that $\Aut(\braket{G}) = \Aut(\braket{H})$.
Hence, if the rank of the parity-check matrix is lower than the rank of the generator matrix, it is more efficient to calculate the automorphisms of the dual code.

The \textbf{hull} of a binary linear code $\braket{G}\cap \braket{H}$ is the intersection between the code and the dual code and is also a binary linear code. 
Automorphisms of the code preserve the hull and so $\Aut(\braket{G}\cap \braket{H}) \ge \Aut(\braket{G})$.
If the hull is trivial (i.e.\ has dimension zero), finding code automorphisms can be mapped directly to a graph isomorphism problem \cite{trivial_hull}.
When the hull has low dimension, the support splitting algorithm decides permutation equivalence in time exponential in the hull dimension and provides invariant coordinate signatures~\cite{Sendrier_2000}.
This method makes finding code automorphisms difficult when the code is self-orthogonal (i.e.\ the code is contained in its dual), however.

\subsection{Spanning Set of Low-Weight Codewords}\label{sec:spanning_set}
In this section we show how code automorphisms can be calculated from a spanning subset of low-weight codewords rather than enumerating all codewords.
Let $G_w$ be the set of codewords of weight $w$ --- we refer to these as the vectors in \textbf{weight class} $w$. 
Because automorphisms preserve codeword weight, $G_w$ must be mapped to itself under any code automorphism and so $\Aut(G_w) \ge \Aut(\braket{G})$.
Let $0<w_1<\cdots< w_m$ be a set of non-zero weights and let $V= \bigcup_i G_{w_i}$ be the combined set of vectors in the weight classes. 
If $V$ spans the code so that $\braket{V} = \braket{G}$ then $\Aut(\braket{G}) = \Aut(V)$ (see \cite{Leon_1982}).
Hence, we can find the automorphism group of a code by calculating the matrix automorphisms of a set of low-weight vector classes $V$ which span the code. This approach is used to find automorphism groups of codes by the Magma computational algebra package \cite{Magma,cannon_handbook_nodate} --- Magma enumerates codeword classes of increasing weight until it has a spanning set.
This method is particularly effective for highly structured codes, for instance certain families of classical and quantum LDPC codes \cite{gallagher_ldpc,Breuckmann_Eberhardt_2021,breuckmann2021balancedproduct}, where the check matrix is known to include all checks of minimum weight and is by definition a spanning set~\cite{autQEC}.

\subsection{Leon's Algorithm for Code Automorphisms}\label{sec:leon}
Leon's algorithm for code automorphisms does not require a spanning set of low-weight codewords. Instead, the input to the algorithm is the generator matrix $G$ plus a set of \textbf{invariant vectors} $V$ which is closed under automorphisms of $\braket{G}$.
The non-zero minimum-weight codewords are often used for the invariant vectors, where $\braket{V} \le \braket{G}$ in general. 
On the other hand, Leon's algorithm is more efficient if the order of $\Aut(V)$ is close to the order of $\Aut(\braket{G})$. 
Hence providing more than one low-weight codeword class may result in better runtime.
A more detailed summary of Leon's algorithm is in \Cref{app:leon}.

\section{Generation of Low-Weight Codeword Classes}\label{sec:low_weight_codewords}
Both Leon's algorithm and the spanning-set method of \Cref{sec:leon,sec:spanning_set} take low-weight codeword classes as input.
The problem of finding low-weight codewords is closely related to distance-finding. 
For distance-finding, we seek a single lowest-weight codeword, rather than an entire weight class. 
Decoding and distance-finding methods that return a single low-weight vector are not directly suitable for our purposes (for example belief-propagation decoders \cite{BB_IBM,ldpc_decoders,Roffe_LDPC_Python_tools_2022}, SAT solvers \cite{shutty2024stimpr703}, connected-cluster search \cite{Dumer_Kovalev_Pryadko_2014,Dumer_Kovalev_Pryadko_2016} and integer-programming or Ising-optimisation methods \cite{landahl2011fault,distance-finding,surface_code_CX,takada2024Ising}).
Variants of the Brouwer--Zimmermann algorithm, such as those used for fixed-weight word enumeration in Magma~\cite{Grassl_BZ,cannon_handbook_nodate}, can instead generate complete low-weight classes without listing all codewords; below we describe how we adapt this approach to certify spanning invariant sets for automorphism-finding.
For larger codes, Brouwer--Zimmermann may not be effective and we use heuristic techniques based on random information-set algorithms which generate a large number of low-weight vectors.

\subsection{Exact Methods for Generation of Low-Weight Codewords}\label{sec:certify}
For binary linear codes with low rank (e.g.\ $r\le 28$), a complete set of codewords can be generated using Gray codes \cite{goos_generating_2003}.
The Brouwer--Zimmermann (BZ) algorithm~\cite{Error_Correcting_Linear_Codes_2006,Grassl_BZ} can be used to generate full weight classes exactly for higher-rank codes where exhaustive enumeration is impractical. 
It first calculates a series of non-overlapping information sets or partial information sets, plus a series of bases $G_i$ in systematic form for each information set. 
The algorithm loops through increasing values of $t \ge 1$ and generates all linear combinations of $t$ rows of each $G_i$. 
This process gives a lower bound $w$ on the weight of any codewords not yet encountered by the algorithm and we know that all codewords with weight less than $w$ have been generated.
The algorithm terminates once the complete weight classes strictly below this bound span the code or the requested number of non-zero classes below it has been found. A work or time limit may end the attempt without a certificate.

Providing the low-weight codeword classes generated by an exact method span the code, we can \textbf{certify} the full automorphism group in the specified action by computing the matrix automorphism group of these classes exactly.

\subsection{Random Information-Set Algorithm}\label{sec:information_set}
Random information-set algorithms are heuristic methods for decoding and distance-finding of classical codes \cite{prange1962,Leon_1988,kruk89,cof90}.
They involve randomly ordering the columns of the generator matrix $G$ of a classical code, then calculating the reduced row echelon form (RREF) via Gaussian elimination. 
This generates many low-weight vectors each iteration and the algorithm is terminated once a saturation condition is met (\Cref{sec:saturation_stop,alg:RIS}). 

\subsection{Refinements to the Random Information-Set Algorithm}\label{sec:random_IS_refinements}
Gaussian elimination is the dominant cost for random information-set algorithms. 
There are several approaches which increase the number of codewords generated each time Gaussian elimination is called.
The Lee--Brickell algorithm~\cite{LeeBrickell1988} involves generating linear combinations of up to $p$ rows of the matrices generated by Gaussian elimination. 
Generating combinations of pairs of rows ($p=2$) gives a good trade-off in practice in terms of codewords generated per unit of time (\Cref{sec:lee_brickell}). 
The Canteaut--Chabaud algorithm uses incremental pivot exchanges to efficiently generate additional codewords (see \Cref{sec:cc_walk}).

Stern's algorithm \cite{Stern} increases the likelihood of finding low-weight codewords by splitting the rows of the reduced matrix into two sets.
We form linear combinations of $p_1$ rows in the first set and $p_2$ rows in the second set which vanish on a chosen set of $\ell$ non-pivot columns (see \Cref{sec:stern}).
We found good results using $p_1=p_2=1$ and $\ell=12$.

\subsection{Saturation Stop Condition}\label{sec:saturation_stop}
When sampling codewords using the information-set algorithm, we use the saturation stop condition to estimate when the desired weight classes have been found.
We track the number of codewords $c$ of weight $w$ produced by the search, repeats included, and the number of distinct codewords $u$.
Now assume that there are $u+1$ unique codewords of weight $w$. For a fixed number $c$ of independent draws with replacement, each word being equally likely, a union bound gives the following upper bound on the probability of missing at least one word.
\begin{equation}\label{eq:one_more}
q(c,u) = (u+1)\left(\frac{u}{u+1}\right)^{c}.
\end{equation}
We use $q(c,u)<\varepsilon$ as a heuristic stopping condition.
For a related stopping rule in distance finding, see
QDistRnd~\cite{QDistRNDGAP}.
When sampling over a number of different weights, we require
$\sum_w q(c_w,u_w)<\varepsilon$.

In the Canteaut--Chabaud information-set walk of \Cref{sec:cc_walk}, sampling is correlated and so does not satisfy the independent sampling assumption for the termination condition.
We address this by counting each codeword at most once between independent random restarts of the walk.

To improve accuracy, we also require that each observed codeword in the target weight classes be sampled a minimum of $M$ times (the \textbf{multi-hit} requirement).
By default, AutKit tracks the lightest non-empty weight classes up to the first weight at which they span the code.
We found that using $\varepsilon=0.005$ and $M=6$ gave accurate results for the datasets in \Cref{sec:codetables_GF2,sec:codetables_QECC}, where we checked the saturation condition every 40 iterations for the lightest observed non-zero weight class.

\section{Quantum Stabiliser Codes}\label{sec:QECC}
In this section we describe quantum stabiliser codes and how the automorphism-finding techniques described for binary linear codes extend to them.
A quantum stabiliser code is defined by specifying a set of Pauli operators acting on $n$ qubits referred to as stabiliser generators. 
The Pauli operators we consider are strings of single-qubit $I, X,Z$ and $Y:=iXZ$ operators with a sign of $\pm 1$ and have eigenvalues of $\pm 1$.
The codespace is the simultaneous $+1$ eigenspace of the stabiliser generators.
The group generated by the stabiliser generators is referred to as the \textbf{stabiliser group} and to define a non-trivial stabiliser code it must not contain $-I$.
The generators commute, and the signs of dependent checks must agree with the corresponding products of independent checks. If the binary labels have rank $n-k$, the code encodes $k$ qubits.

A frequently used class of quantum stabiliser codes are CSS codes \cite{CSS_codes,Steane_1996} where the stabiliser generators can be partitioned into $X$-checks $H_X$ (tensor products of $I$ and $X$ operators) and $Z$-checks $H_Z$ (tensor products of $I$ and $Z$ operators).

\subsection{Binary Representations of Stabiliser Codes}\label{sec:QECC_binary_rep}
For distance-finding and automorphism-finding, it is convenient to map the stabiliser group to a binary linear code via the \textbf{binary vector representation} of Pauli operators.
Pauli strings with $\pm 1$ eigenvalues are of the form $\pm\mathrm{HW}(\mathbf{x}|\mathbf{z})$ where $\mathbf{x}\in\F^n$ is the $X$-component of the operator, $\mathbf{z}\in\F^n$ is the $Z$-component, and
\begin{align}
    \mathrm{HW}(\mathbf{x}|\mathbf{z}) = \prod_{0 \le j <n} i^{x_j z_j}X_j^{x_j} Z_j^{z_j},\label{eq:pauli_HW_form}
\end{align}
writing $X(\mathbf{x}):=\prod_{0\le j<n} X_j^{x_j}$ and $Z(\mathbf{z}):=\prod_{0\le j<n} Z_j^{z_j}$.
Whether two Pauli operators commute can be determined from the vector representation using the \textbf{symplectic inner product}:
\begin{align}
    \braket{(\mathbf{x}_1|\mathbf{z}_1),(\mathbf{x}_2|\mathbf{z}_2)}:=\mathbf{z}_1 \cdot \mathbf{x}_2 + \mathbf{x}_1 \cdot \mathbf{z}_2 = (\mathbf{x}_1|\mathbf{z}_1)\Omega (\mathbf{x}_2|\mathbf{z}_2)^T
\end{align}
where operations are modulo 2 and $\Omega:=\begin{bmatrix}
    0&I_n\\I_n&0
\end{bmatrix}$ swaps the $X$ and $Z$ components of Pauli operators.
The check matrix for a stabiliser code is defined as $H_2:=[H_x|H_z]$ where $H_x$ are the $X$-components of the stabiliser generators and $H_z$ the $Z$-components (for a CSS code, $H_2=\begin{bmatrix}H_X&0\\0&H_Z\end{bmatrix}$) --- we refer to this representation as the \textbf{symplectic} or \textbf{two-block representation}. 
The vector representatives of the stabiliser group correspond to the binary linear code $\braket{H_2}$.
The generator matrix $G_2$ of the dual code satisfies $H_2\Omega G_2^T=0$.
As the stabilisers must commute, $\braket{H_2}$ is a self-orthogonal code with $\braket{H_2} \le \braket{G_2}$ and logical Pauli classes can be identified with the quotient $\braket{G_2} / \braket{H_2}$.

The weight of a Pauli operator (i.e.\ number of qubits on which it has a non-trivial action) can be derived from the vector representation via the \textbf{symplectic weight} $\wt(\mathbf{x})+\wt(\mathbf{z}) - \wt(\mathbf{xz})$ where $\mathbf{xz}$ is the component-wise product of $\mathbf{x}$ and $\mathbf{z}$.

We can also define a three-block representation of stabiliser codes which is useful for both automorphism-finding \cite{Calderbank_Rains_Shor_Sloane_1998,autQEC} and distance-finding \cite{White_Grassl_2006,Hernando_Quintana-Orti_Grassl_2024,distance-finding}.
The check matrix in three-block form is given by $H_3:=[H_x|H_z|H_x\oplus H_z]$.
The Pauli weight of an operator in three-block form is half the Hamming weight, and commutation relations are captured by the ordinary dot product of the vector forms.
One of the advantages of the three-block representation is that it treats the three Pauli axes symmetrically. Each non-identity single-qubit Pauli has binary weight two, although distinct words of the same weight can still be sampled at different rates.

When taking the reduced row echelon form of a check matrix in three-block form, grouping columns which correspond to the same qubit is a heuristic for finding low-weight vectors.
For the random information-set and Stern algorithms, we use the method discussed in \cite{distance-finding} to reorder random permutations so that columns corresponding to the same qubit are eliminated in sequence.
Because the three columns corresponding to a qubit sum to zero, there may be at most two pivots in these columns (see \cite{White_Grassl_2006}).
On this layout a Canteaut--Chabaud walk step can exchange one or two pivots. AutKit first attempts a qubit move with probability $15/16$ and a single-column exchange otherwise. If that attempt fails it tries the other move (\Cref{sec:cc_walk}).

\subsection{Automorphisms of Quantum Stabiliser Codes}\label{sec:QECC_auts}
We now describe how the concept of automorphisms of binary linear codes described in \Cref{sec:classical_codes} translates to quantum stabiliser codes.
Following the results set out in \Cref{sec:basic_techniques}, the binary linear code $\braket{H_2}$ generated by the check matrix is contained in its symplectic dual $\braket{G_2}$ --- hence $\rank(H_2) \le \rank(G_2)$.
For the three-block representation $H_3H_3^T=H_2\Omega H_2^T=0$. Taking the ordinary hull of $\braket{H_3}$ therefore gives no dimension reduction and hence does not reduce the computational complexity.

In~\cite{Calderbank_Rains_Shor_Sloane_1998}, the authors show that stabiliser codes can be mapped to self-orthogonal additive codes over $\mathbb{F}_4$, the field with four elements. 
Automorphisms of stabiliser codes then correspond to coordinate permutations together with coordinate-wise multiplication by non-zero elements of $\mathbb{F}_4$ and field conjugation ($S_3\wr S_n$, corresponding to qubit SWAP operations and single-qubit Clifford gates in $\braket{H,S}$).
In~\cite{autQEC}, these operations are referred to as \textbf{SWAP-transversal} Clifford operations; they include the Hadamard-type fold-transversal gates of~\cite{moussa_transversal_2016,fold_transversal,Quintavalle_2023}, whereas phase- and CZ-type fold-transversal gates additionally apply two-qubit entangling gates across paired qubits (\Cref{sec:fold_gates}).

Automorphism groups can be calculated by using various binary matrix representations of the stabiliser group and applying restrictions by group intersection.
There are a number of different ways to define equivalence classes of stabiliser codes which correspond to different restrictions on allowed single-qubit Clifford transformations.
\begin{enumerate}
    \item Permutation equivalence (SWAP): two stabiliser codes are equivalent if they are the same up to permutations of the qubits. 
    In the two-block representation $H_2 := [H_x|H_z]$, permutation automorphisms of the code are column permutations of the form $\sigma\oplus\sigma$ preserving $\braket{H_2}$ while keeping the $X$ and $Z$ blocks separate.
    For CSS codes, it is sufficient to calculate $\Aut(\braket{H_X}) \cap \Aut(\braket{H_Z})$.
    
    \item Equivalence up to permutations and Hadamard gates (SWAP+$H$): for this type of automorphism, we use the two-block representation of \Cref{sec:QECC_binary_rep} $H_2:=[H_x|H_z]$ together with $B_2:=[I_n|I_n]$ to restrict to valid SWAP+$H$ automorphisms \cite{autQEC} and calculate $\Aut(\braket{H_2}) \cap \Aut(\braket{B_2})$ (for Tanner-graph automorphisms of CSS check rows when the unlabelled $\{X,Z\}$ check partition is preserved, this corresponds to `forgetting' whether checks are $X$ or $Z$ type \cite{fold_transversal} and finding $\Aut\!\big(\begin{bmatrix}H_X\\H_Z\end{bmatrix}\big)$, up to $H^{\otimes n}$ when $\braket{H_X}=\braket{H_Z}$).
    For CSS codes, the elements that exchange the $X$ and $Z$ check spaces are \emph{ZX-dualities}; involutive symmetries in this group also induce entangling \emph{fold-transversal} \cite{fold_transversal, moussa_transversal_2016} gates (\Cref{sec:fold_gates}).
    
    A similar technique can be used to find SWAP+$S$ and SWAP+$\sqrt{X}$ automorphisms using modified binary representations (see \cite{autQEC});
    \item Equivalence up to SWAP-transversal Clifford operations: two codes are equivalent if they map to each other via qubit permutations and any element of the single-qubit Clifford group $\braket{H,S}$.
    Using the three-block representation $H_3:=[H_x|H_z|H_x\oplus H_z]$ together with $B_3:=[I_n|I_n|I_n]$ to restrict to valid SWAP-transversal operations, we calculate $\Aut(\braket{H_3}) \cap \Aut(\braket{B_3})$ --- see \cite{Calderbank_Rains_Shor_Sloane_1998,autQEC}.
\end{enumerate}

\subsubsection{Matrix Automorphisms for Quantum Stabiliser Codes}\label{sec:QECC_matrix_auts}
Matrix automorphisms of a stabiliser code correspond to SWAP-transversal operations which map stabiliser generators to stabiliser generators.
Such automorphisms can be found by mapping to a graph isomorphism problem using the method in \cite{cross2025smallbinarystabilizersubsystem}.
We start with either the two-block representation (for SWAP+$H$, SWAP+$S$ or SWAP+$\sqrt{X}$ automorphisms) or three-block representation (for all SWAP-transversal automorphisms) of the checks.
As for binary linear codes, we create a bi-coloured graph with nodes for each row (check) and column (variable) of the representation. 
To restrict to valid single-qubit Clifford transformations, we add an edge between variables corresponding to the same qubit (for proofs see~\cite{cross2025smallbinarystabilizersubsystem,webster2026heuristicoptimalsynthesiscnot}).

For highly structured qLDPC code families, a spanning set of all low-weight elements of the stabiliser group can be calculated easily from the check matrix.
Listing these in a (generally over-complete) check matrix and finding matrix automorphisms yields the full automorphism group of the code without the use of Leon's algorithm (\Cref{sec:leon}).
This technique works for qLDPC code families such as toric, colour, bivariate bicycle and affine-permutation (APM or Kasai) codes for instance (see \cite{Breuckmann_Eberhardt_2021,kitaev_fault-tolerant_2003,color_codes,BB_IBM,kasai_codes}).

\subsubsection{Code Automorphisms for Quantum Stabiliser Codes}\label{sec:QECC_code_auts}
Both the spanning-set method and Leon's algorithm require the generation of a set of low-weight codewords $V$. In this work, we generate low-weight Pauli classes of stabilisers using either the two- or three-block representation of the check matrix. If using the two-block representation, the symplectic weight must be used, whereas the Pauli weight for the three-block representation is half the Hamming weight (see \Cref{sec:QECC_binary_rep}).

To restrict automorphisms to valid Clifford operations, we append the $B_2:=[I_n|I_n]$ or $B_3:=[I_n|I_n|I_n]$ matrix to $V$, depending on whether we are using the two- or three-block representation.
Providing there are no other rows in $V$ of Hamming weight 2 or 3 respectively (or placing $B_2,B_3$ in a distinct row class), this applies the constraint without needing to calculate intersections of permutation groups (which is computationally expensive in general).

\subsection{Analysis of Logical Actions}
\label{sec:logical_subgroups}
In this section, we analyse the logical action of each physical generator~\cite{autQEC} and use the resulting matrices to test group membership for target gates and compute the order of the resulting logical subgroup.

\subsubsection{Logical Actions and Subgroups}
Let $A=\braket{a_1,\ldots,a_s}$ be a group of physical automorphisms and choose a logical Pauli basis $(\overline X_0,\ldots,\overline X_{k-1},\overline Z_0,\ldots,\overline Z_{k-1})$ for the quotient $\braket{G_2}/\braket{H_2}$. Each automorphism $a_i$ acts on this quotient and is represented by a $2k\times2k$ binary symplectic matrix $F_i$. These matrices can be calculated by applying the physical operation to the logical operators and expressing the result in the chosen logical basis, up to stabilisers \cite{autQEC}.

The logical actions define a homomorphism
\begin{equation}
 \rho:A\longrightarrow\Sp(2k,2),\qquad
 L=\rho(A)=\braket{F_1,\ldots,F_s}.
\end{equation}
Here angle brackets denote group generation via matrix multiplication modulo $2$. We refer to $L$ as the \textbf{logical subgroup} generated by the automorphisms, with Clifford operations identified modulo logical Paulis. For a logical Pauli expressed as a symplectic vector $v$ (see \Cref{sec:QECC_binary_rep}), the action is $v\mapsto vF_i$. Applying $F_i$ followed by $F_j$ therefore gives $F_iF_j$. Each matrix satisfies $F_i\Omega_kF_i^T=\Omega_k$, where $\Omega_k=\bigl[\begin{smallmatrix}0&I_k\\I_k&0\end{smallmatrix}\bigr]$.

Different physical automorphisms may have the same logical action. The subgroup $K=\ker\rho$ consists of those acting trivially on logical Pauli labels, and the first isomorphism theorem gives
\begin{equation}
 L\cong A/K,\qquad |A|=|K|\,|L|.
\end{equation}
For example, the $[[7,1,3]]$ Steane code has a SWAP-transversal automorphism group of order $1008$ and a logical group of order $6$, so $|K|=168$.
For the $[[4,2,2]]$ code, the corresponding orders are $144$ and $36$, giving $|K|=4$.

\subsubsection{Logical Group Order and Gate Synthesis via Pauli-Fixing Chains}\label{subsubsec:schreier_sims}
To determine whether a logical Clifford action can be implemented using automorphisms, we test whether its matrix belongs to $L$. If so, then we can express it as a product of the $F_i$ generators, and hence as a product of physical automorphism generators. 

To avoid enumerating $L=\braket{F_1,\ldots,F_s}\le\Sp(2k,2)$, which becomes intractable when $|L|$ is large, we use the Schreier--Sims algorithm~\cite{sims1970,seress2003,holt2005handbook, matrixSchreier}. Since the Clifford group fixes the Pauli group, our basis consists of logical Pauli labels, so the order and membership results concern Cliffords modulo Paulis.

Write $(\overline P_1,\ldots,\overline P_{2k})=(\overline X_0,\ldots,\overline X_{k-1},\overline Z_0,\ldots,\overline Z_{k-1})$ for the chosen logical Pauli generators, represented as the standard unit row vectors $e_1,\ldots,e_{2k}\in\F^{2k}$.
Under $v\mapsto vF$, the image $e_i F$ is simply the $i$th row of $F$, giving the logical Pauli to which $F$ maps $\overline P_i$.
If a Clifford matrix $F\in L$ fixes every generator $\overline P_1,\ldots,\overline P_{2k}$ ($e_i F=e_i$ for all $i=1,\ldots,2k$), every row of $F$ equals $e_i$ and therefore $F=I_{2k}$.
In group-theoretic terms, the vector-space basis $B=(e_1,\ldots,e_{2k})$ of $\F^{2k}$ serves as a \textbf{base} of length $2k$ for $L$, defining a nested chain of \textbf{Pauli-fixing subgroups}
\begin{equation}
 L=L^{(0)}\ge L^{(1)}\ge\cdots\ge L^{(2k)}=\{I_{2k}\},\qquad
 L^{(i)}=\{F\in L : e_1 F=e_1,\ \ldots,\ e_i F=e_i\},
\end{equation}
where $L^{(i)}$ consists of all logical Clifford operations in $L$ that leave the first $i$ logical Pauli generators $\overline P_1,\ldots,\overline P_i$ invariant.
At step $i\in\{1,\ldots,2k\}$, let
\begin{equation}
 \Delta_i=\{e_i F : F\in L^{(i-1)}\}\subseteq\F^{2k}\setminus\{0\}
\end{equation}
be the \textbf{constrained Pauli orbit} of $\overline P_i$ --- the set of logical Paulis reachable from $\overline P_i$ using gates in $L$ that already fix $\overline P_1,\ldots,\overline P_{i-1}$ --- and for each $v\in\Delta_i$ store one witness gate (transversal representative) $T_{i,v}\in L^{(i-1)}$ satisfying $e_i T_{i,v}=v$.
By the orbit--stabiliser theorem, $[L^{(i-1)}:L^{(i)}]=|\Delta_i|$, so the exact logical group order is the product of reachable Pauli counts across the $2k$ levels:
\begin{equation}
 |L|=\prod_{i=1}^{2k}|\Delta_i|.
\end{equation}

Computing $\Delta_i$ for $i\ge 2$ requires care. Sometimes none of the original generators $F_1,\ldots,F_s$ fixes $\overline P_1,\ldots,\overline P_{i-1}$ individually, even though products of them do (for instance, on one logical qubit neither $F_H=\bigl[\begin{smallmatrix}0&1\\1&0\end{smallmatrix}\bigr]$ nor $F_H F_S=\bigl[\begin{smallmatrix}0&1\\1&1\end{smallmatrix}\bigr]$ fixes $\overline X_0$, yet their product $(F_H F_S)F_H=\bigl[\begin{smallmatrix}1&0\\1&1\end{smallmatrix}\bigr]$ does).
A \textbf{strong generating set} for $L$ relative to $B$ is an augmented set of gates $\mathcal{S}\supseteq\{F_1,\ldots,F_s\}$ in $L$ such that the subset fixing the first $i-1$ logical Paulis generates the entire Pauli-fixing subgroup at every level:
\begin{equation}
 L^{(i-1)}=\braket{\mathcal{S}\cap L^{(i-1)}}\qquad\text{for all }i=1,\ldots,2k.
\end{equation}
Given $\mathcal{S}$, each constrained Pauli orbit $\Delta_i$ and its witnesses $T_{i,v}$ are obtained by a breadth-first search applying matrices in $\mathcal{S}\cap L^{(i-1)}$ to $e_i$; how $\mathcal{S}$ itself is completed via Schreier's lemma (and how the same chain computes physical permutation-group intersections) is detailed in \Cref{app:schreier_sims}.

Once the orbits $\Delta_i$ and witnesses $T_{i,v}$ are known, testing whether a target logical Clifford $F\in\Sp(2k,2)$ lies in $L$ --- and synthesising it from physical automorphisms --- reduces to restoring one row of $F$ at a time to the identity (\textbf{sifting}, \Cref{alg:sift}).
Starting from $R\gets F$, at step $i$ the residual matrix $R$ already fixes $\overline P_1,\ldots,\overline P_{i-1}$, so its $i$th row $v_i=e_i R$ must belong to $\Delta_i$ whenever $F\in L$.
Multiplying on the right by $T_{i,v_i}^{-1}$ restores row $i$ to $e_i$ ($v_i T_{i,v_i}^{-1}=e_i$) without disturbing rows $1,\ldots,i-1$ (since $T_{i,v_i}\in L^{(i-1)}$ fixes $e_1,\ldots,e_{i-1}$), reducing $R$ to $I_{2k}$ after $2k$ steps and yielding the exact decomposition $F=T_{2k,v_{2k}}\cdots T_{1,v_1}$.

\begin{algorithm}[H]
\caption{Logical Clifford membership and synthesis via Pauli-fixing chain sifting}\label{alg:sift}
\begin{algorithmic}[1]
\Require Target symplectic matrix $F\in\Sp(2k,2)$, Pauli orbits $\Delta_1,\ldots,\Delta_{2k}$ and witnesses $T_{i,v}\in L^{(i-1)}$
\Ensure Whether $F\in L$, and a factorisation $F=T_{2k}\cdots T_1$ into generators of $L$ when $F\in L$
\State $R\gets F$
\For{$i=1,\ldots,2k$}
  \State $v_i\gets e_i R$ \Comment{logical Pauli image of $\overline P_i$ (row $i$ of $R$)}
  \If{$v_i\notin\Delta_i$} \State \Return $F\notin L$ \EndIf
  \State $T_i\gets T_{i,v_i}$;\quad $R\gets R\,T_i^{-1}$ \Comment{fixes $\overline P_i$ while preserving $\overline P_1,\ldots,\overline P_{i-1}$}
\EndFor
\If{$R\neq I_{2k}$} \State \Return $F\notin L$ \EndIf
\State \Return $F\in L$ and verified decomposition $F=T_{2k}T_{2k-1}\cdots T_1$
\end{algorithmic}
\end{algorithm}

For example, on $k=2$ logical qubits with basis $(\overline X_0,\overline X_1,\overline Z_0,\overline Z_1)$, consider the subgroup $L=\braket{F_{H_1},F_{\mathrm{CZ}_{0,1}}}$: its Pauli orbits are $\Delta_1=\{\overline X_0,\allowbreak\overline X_0\overline Z_1,\allowbreak\overline X_0\overline X_1,\allowbreak\overline X_0\overline X_1\overline Z_0\overline Z_1\}$ ($|\Delta_1|=4$, witness $T_1=F_{\mathrm{CZ}_{0,1}}F_{H_1}$ for $\overline X_0\overline X_1$), $\Delta_2=\{\overline X_1,\overline Z_1\}$ ($|\Delta_2|=2$, witness $T_2=F_{H_1}$ for $\overline Z_1$), and $|\Delta_3|=|\Delta_4|=1$, giving $|L|=4\times 2\times 1\times 1=8$.
Sifting the target $F_{\mathrm{CX}_{0,1}}$ reads row $1$ as $v_1=\overline X_0\overline X_1\in\Delta_1$ (peeling $T_1$ to leave $R=F_{H_1}$), then row $2$ as $v_2=\overline Z_1\in\Delta_2$ (peeling $T_2$ to leave $R=I_4$), returning $F_{\mathrm{CX}_{0,1}}=T_2 T_1=F_{H_1}F_{\mathrm{CZ}_{0,1}}F_{H_1}$. In contrast, $\mathrm{SWAP}_{0,1}$ is rejected at $i=1$ since $v_1=\overline X_1\notin\Delta_1$.

The same test applies to arbitrary logical Clifford generators. Once the stabiliser chain has been constructed, testing membership requires at most $2k$ orbit lookups and $2k$ multiplications of $2k\times 2k$ binary matrices, independently of the group order. However, constructing the chain can become prohibitively expensive when the Pauli orbits grow exponentially in $k$, hence in our implementation we set a time or memory limit.

\subsection{Fold-Transversal Gates from Automorphisms}\label{sec:fold_gates}
While SWAP-transversal automorphisms use only single-qubit Cliffords and permutations, an \emph{involutive} qubit permutation $\tau\in S_n$ ($\tau^2=\id$) partitions the qubits into fixed points $\mathrm{Fix}(\tau)=\{i:\tau(i)=i\}$ and disjoint pairs $\{i,\tau(i)\}$ ($i<\tau(i)$). This gives candidate constant-depth \textbf{fold-transversal} Clifford gates~\cite{moussa_transversal_2016,fold_transversal} that apply single-qubit Cliffords on $\mathrm{Fix}(\tau)$ and two-qubit gates across each pair $\{i,\tau(i)\}$. Each candidate must preserve the stabilisers after Pauli correction.

For a CSS code, suppose $\tau$ is an involutive ZX-duality whose $n\times n$ permutation matrix $\Pi_\tau$ ($(\Pi_\tau)_{i,\tau(i)}=1$) exchanges the check spaces, $\braket{H_X\Pi_\tau}=\braket{H_Z}$ (and hence $\braket{H_Z\Pi_\tau}=\braket{H_X}$). It induces two phase-fold layers:
\begin{enumerate}
    \item \textbf{$Z$-type ($\mathrm{CZ}$) phase-fold}:
    \begin{equation}
        U_Z(\tau) = \Big(\prod_{i\in\mathrm{Fix}(\tau)} S_i\Big)\Big(\prod_{i<\tau(i)} \mathrm{CZ}_{i,\tau(i)}\Big) Z(\mathbf{u}),\qquad \mathbf{u}\in\F^n.
    \end{equation}
        This commutes with every $Z$-check. Under conjugation, $S_i:X_i\mapsto iX_i Z_i$ and $\mathrm{CZ}_{i,\tau(i)}:X_i\mapsto X_i Z_{\tau(i)}$, mapping each $X$-check $X(\mathbf{x})$ up to sign to $X(\mathbf{x})\,Z(\mathbf{x}\Pi_\tau)$, which lies in the unsigned stabiliser group since $\mathbf{x}\Pi_\tau\in\braket{H_Z}$. Moreover, $H_X H_Z^T=0$ implies $\mathbf{x}\cdot(\mathbf{x}\Pi_\tau)\equiv|\supp(\mathbf{x})\cap\mathrm{Fix}(\tau)|\equiv 0\pmod 2$, so the induced check signs are $\pm 1$ and $\F$-linear in $\mathbf{x}\in\braket{H_X}$; solving $H_X\mathbf{u}^T=\mathbf{s}^T$ over $\F$, where $\mathbf{s}$ records the induced signs on the rows of $H_X$, yields the Pauli correction $Z(\mathbf{u})$ restoring $+1$ eigenvalues.

    \item \textbf{$X$-type ($\mathrm{XCX}$) phase-fold}: exchanging the roles of $X$ and $Z$ (conjugating the gate layer by $H^{\otimes n}$) gives
    \begin{equation}
        U_X(\tau) = \Big(\prod_{i\in\mathrm{Fix}(\tau)} \sqrt{X}_i\Big)\Big(\prod_{i<\tau(i)} \mathrm{XCX}_{i,\tau(i)}\Big) X(\mathbf{v}),\qquad \mathbf{v}\in\F^n,
    \end{equation}
    with $\sqrt{X}=HSH$ and $\mathrm{XCX}=(H\otimes H)\mathrm{CZ}(H\otimes H)$, which fixes $X$-checks and maps each $Z$-check $Z(\mathbf{z})$ to $+Z(\mathbf{z})\,X(\mathbf{z}\Pi_\tau)$ ($\mathbf{z}\Pi_\tau\in\braket{H_X}$).
\end{enumerate}
Similarly, $Y$-basis conjugation gives candidate $\sqrt{Y}$ and $\mathrm{YCY}$ folds. Sector-preserving involutions $\tau\in\Aut(\braket{H_X})\cap\allowbreak\Aut(\braket{H_Z})$ yield $\mathrm{CX}_{i,\tau(i)}$ fold layers whenever the resulting half-fold preserves $\braket{H_X}$ and $\braket{H_Z}$.

To extract fold-transversal gates from a known automorphism group $A$, we project onto its qubit-permutation image $A_{\mathrm{perm}}\le S_n$. Because conjugating a fold layer for $\tau$ by an automorphism $\sigma$ yields the fold layer for $\sigma\tau\sigma^{-1}$, it suffices to test one representative $\tau$ per conjugacy class of involutions in $A_{\mathrm{perm}}$ (obtained from its Sylow $2$-subgroups) and solve the $\F$-linear system for the Pauli sign correction~\cite{autQEC}. Adjoining these fold layers to the SWAP-transversal automorphisms enlarges the group of fault-tolerant circuits (with fault spread at most $2$), whose logical group we analyse via \Cref{sec:logical_subgroups}. We note that products of fold-transversal gates can potentially spread faults further, reducing the fault distance of a circuit.

\section{The AutKit Package}\label{sec:AutKit}
AutKit is an open-source Python library implementing end-to-end automorphism-finding and logical Clifford analysis for classical binary linear codes and quantum stabiliser codes (CSS and non-CSS), scaling to much larger instances than general-purpose algebra systems such as Magma, GAP and SageMath~\cite{Magma,GAP4,SageMath}.
Performance-critical routines --- including the random information-set, Lee--Brickell, Stern and Canteaut--Chabaud low-weight samplers (\Cref{sec:low_weight_codewords}) as well as stabiliser-chain logical group algorithms --- are implemented in C++, alongside nauty and Traces~\cite{MCKAY201494} for matrix automorphisms and an updated build of Leon's partition-backtrack solver Desauto (\texttt{desauto}) for both matrix and code automorphisms.
The package returns generators of the automorphism group together with their physical circuits and logical actions~\cite{autQEC}.

\subsection{Default Automorphism-Finding Procedure}\label{sec:default_procedure}
By default, AutKit computes the automorphism group of a code through the following steps:
\begin{enumerate}
    \item Split the code into indecomposable components and combine equivalent copies by wreath products (\Cref{sec:basic_techniques}). For binary codes either the code or its dual may be used, and we switch to the dual check matrix $H$ whenever $\rank(H)<\rank(G)$. For stabiliser codes, we use the two- or three-block representation $H_2$ or $H_3$ of \Cref{sec:QECC_binary_rep}.
    \item Generate low-weight codeword classes on each component:
    \begin{enumerate}
        \item Rank $r \le 20$: exhaustive Gray-code enumeration (\Cref{sec:certify}), streaming all $2^r\le 2^{20}$ codewords directly;
        \item Rank $r > 20$: bounded Brouwer--Zimmermann certification (\Cref{sec:certify}), capped by default at $2\times 10^{10}$ enumerated row combinations (or half of the low-weight time limit when a timeout is set, stopping early when the projected count exceeds the budget);
        \item Fallback when certification exceeds its budget: exhaustive Gray-code enumeration if $20 < r \le 28$ (\Cref{sec:certify}), and otherwise ($r > 28$) heuristic random information-set Gaussian elimination with the Lee--Brickell ($p=2$) pair scan on dense matrices (\Cref{sec:information_set,sec:lee_brickell}), stopping at the multi-hit saturation condition $\sum_w q(c_w,u_w) < \varepsilon$ with $\varepsilon = 0.005$ and $M=6$ (\Cref{sec:saturation_stop}).
    \end{enumerate}
    \item Compute the automorphism group from the retained low-weight classes using Leon's Desauto code-automorphism solver when $n < 256$ or the binary representation has fewer than $512$ columns, and Traces on wider inputs (\Cref{sec:leon,sec:QECC_auts}).
\end{enumerate}
If an exact method produces low-weight classes that span the code (or check space), the returned group is certified as the full automorphism group. 
Otherwise, the returned generators form a verified subgroup of the full automorphism group.

For quantum codes, AutKit also provides routines to analyse the logical Clifford group generated by automorphisms:
\begin{enumerate}
    \item Determine the logical symplectic action of each automorphism generator.
    \item Construct a Pauli-fixing stabiliser chain and strong generating set to compute the exact order of the logical group $L$, test target-gate membership, and synthesise logical gates (\Cref{sec:logical_subgroups}).
    \item Extract fold-transversal gates from involutive automorphisms (including ZX-dualities on CSS codes) using \Cref{sec:fold_gates} and compute the order of the logical group generated jointly with $L$.
\end{enumerate}

\section{Examples}\label{sec:examples}
We first benchmark the low-weight codeword samplers, automorphism-finding backends, and logical gate search on best-known-distance classical and stabiliser codes from codetables.de~\cite{codetables}.
We then apply AutKit to structured qLDPC families --- bivariate bicycle~\cite{BB_IBM}, affine-permutation~\cite{kasai_codes}, QGPU~\cite{gu2026qgpuparallellogicquantum}, and quantum Tanner~\cite{quantum_tanner} codes --- and finally analyse detector error models (\Cref{sec:dem}).
All AutKit wall-clock timings use a single thread, measured on an Apple M4 (\Cref{fig:auts_codetables} uses an archived single-thread run on a higher-memory host, and Magma timings are single-thread CPU times).

\subsection{Half-Rate Binary Linear Codes}\label{sec:codetables_GF2}
To benchmark the methods for finding low-weight codewords set out in \Cref{sec:low_weight_codewords}, we used a set of 31 binary linear codes (every fourth code by length from the 124 half-rate codes on codetables.de \cite{codetables} with $k\ge 30$ and no all-zero columns). 
The rationale for selecting half-rate codes is that these are challenging for distance-finding (see \cite{Dumer_Kovalev_Pryadko_2014}), and restricting to $k\ge 30$ excludes codes where codewords can be enumerated exhaustively.

The algorithms we benchmarked are the random information-set algorithm with Gaussian elimination and pair scan (referred to below as GE), Stern's algorithm (Stern) and random information-set elimination with Canteaut--Chabaud walk (GE+CC1, see \Cref{sec:information_set,sec:lee_brickell,sec:stern,sec:cc_walk}).
For Stern's algorithm, we used the settings $p_1=p_2=1$ and window size $\ell=12$.
For each code in the dataset, our aim is to fill out the entire set of unique codewords at the lowest weight $w_1$ using the saturation stop ($\varepsilon=0.005$, $M=6$; see \Cref{sec:saturation_stop}). 

Not all runs reached saturation before the 1000~s cap, but all runs that did saturate found the complete minimum-weight codeword class and results are summarised in \Cref{tab:saturation}.
We found that time to saturation grows with the minimum codeword weight $w_1$ (\Cref{fig:saturation-gf2}). An advantage of our method is that where AutKit reaches the time limit, in most cases it still returns a non-trivial subgroup of automorphisms, although this group is not certified to be the full automorphism group.

For this dataset, GE (with the Lee--Brickell pair scan) achieved the lowest search times, running $3.2\text{--}3.9\times$ faster than GE+CC1 and $7.8\text{--}11.6\times$ faster than Stern on codes where both methods saturated.

In \Cref{tab:backends} we benchmark the automorphism-finding backends available via AutKit --- code automorphisms via Desauto, and matrix automorphisms via Desauto, nauty and Traces --- across the 99 half-rate binary codes on codetables.de with second weight class $w_2\le 24$ ($2\le n\le 158$).
For each method, we used the same input matrix $V$ whose rows comprise the two lightest observed non-zero codeword classes, or the sole class when only one was available. 
Processing time is correlated with the total weight $W$ of the input matrix, which we plot in \Cref{fig:auts_codetables_gf2}.
We see that nauty and Traces are very competitive for smaller inputs, while as the input weight increases the relative scaling of Desauto (code) improves: on the heaviest inputs it exhibits the shallowest scaling and lowest memory footprint, and it was the only method able to complete all 99 codes. 

In \Cref{fig:magma-gf2} we compare end-to-end processing time of AutKit's default procedure (\Cref{sec:default_procedure}) versus Magma across 83 half-rate codes ($2\le n\le 248$), spanning all 56 small-to-moderate instances where Magma results were available ($n\le 83$, $w_1\le 16$) together with larger instances from the saturation set.
AutKit certifies smaller and moderate codes by enumeration or Brouwer--Zimmermann certification, and falls back on larger codes to GE (with Lee--Brickell pair scan, $\varepsilon=0.005$, $M=6$) followed by Desauto (code). 
AutKit certified matching orders in all 56 cases with Magma data. Of the 27 additional codes, eight were certified and 19 yielded verified subgroups. Whilst Magma is fast on small codes, processing time grows steeply after $w_1=8$ and above $w_1=16$ became prohibitive. Our default procedure finds automorphism groups for codes far larger than is possible via Magma.

\subsection{Self-Dual Stabiliser Codes}\label{sec:codetables_QECC}
We then benchmarked low-weight codeword and automorphism-finding methods using self-dual non-CSS quantum codes from codetables.de \cite{codetables}.
These correspond to stabiliser states with $k=0$. 
The rationale for selecting self-dual codes is that codetables.de has an example for each $n\le 256$ and they are challenging for distance-finding (see \cite{Dumer_Kovalev_Pryadko_2014}).

\begin{figure}[H]
    \centering
    \begin{subfigure}{0.49\linewidth}
    \centering
    \includegraphics[width=\linewidth]{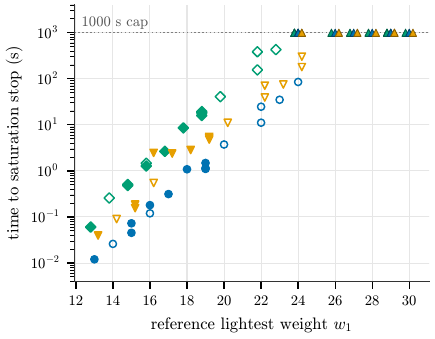}
    \caption{Half-rate binary codes, $k\ge30$}
    \label{fig:saturation-gf2}
    \end{subfigure}\hfill
    \begin{subfigure}{0.49\linewidth}
    \centering
    \includegraphics[width=\linewidth]{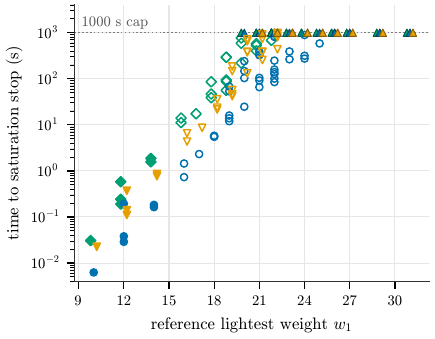}
    \caption{Self-dual stabiliser codes, $n\ge30$}
    \label{fig:saturation-qecc}
    \end{subfigure}

    \vspace{0.2em}
    \includegraphics[width=\linewidth]{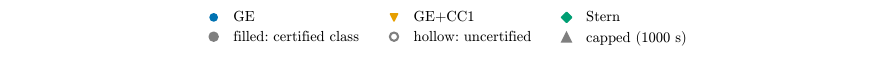}
    \vspace{0.3em}

    \begin{subfigure}{0.99\linewidth}
    \centering
    \small
    \input{data/saturation_summary.tex}
    \caption{Summary table for both datasets: \emph{Capped}: runs reaching the 1000~s cap. \emph{Saturated}: runs reaching the saturation stop ($\varepsilon=0.005$,
        $M=6$). \emph{Incomplete}: saturated runs missing codewords from the reference minimum-weight class. \emph{Median time}: median search time over each method's saturated runs. \emph{Time ratio}: geometric mean of search time relative to GE over codes where both methods saturated (below 1 is
    faster), reported for smaller ($w_1<16$) and larger ($w_1\ge16$) minimum weights.}
    \label{tab:saturation}
    \end{subfigure}
    \caption{Heuristic low-weight codeword-finding benchmark for random information-set Gaussian elimination with pair scan (GE), GE plus Canteaut--Chabaud 
    information-set walk (GE+CC1) and Stern's algorithm on the codetables.de half-rate binary codes ($k\ge30$, 31 codes) and self-dual stabiliser codes ($n\ge30$, 57
    codes, three-block Pauli weight).
    Each run used one thread and stopped once the lightest codeword class met the saturation condition ($\varepsilon=0.005$,
    $M=6$, checked every 40 iterations), subject to a 1000~s cap.
    Filled marks denote agreement with a certified reference and hollow marks agreement with the best observed class.
    Triangles at 1000~s denote capped runs.}
    \label{fig:saturation}
    \end{figure}

We first compare the heuristic low-weight codeword-finding methods of \Cref{sec:low_weight_codewords} on 57 self-dual codes (every fourth code with $30\le n\le 255$).
For all three methods, we used the three-block representation of the code to treat the three Pauli axes symmetrically.
For Stern's algorithm, we again used $p_1=p_2=1$ and $\ell=12$.
In \Cref{tab:saturation} we see that no saturated run returned an incomplete weight class across all three methods.
In \Cref{fig:saturation-qecc} we plot search time to saturation versus minimum codeword weight $w_1$ and see that GE (with pair scan) again has the lowest saturation time ($3.6\text{--}3.9\times$ faster than GE+CC1 and $6.3\text{--}7.0\times$ faster than Stern on codes where both saturated) and saturates the most codes (41 of 57).

\begin{figure}[H]
\centering
\begin{subfigure}{0.49\linewidth}
\centering
\includegraphics[width=\linewidth]{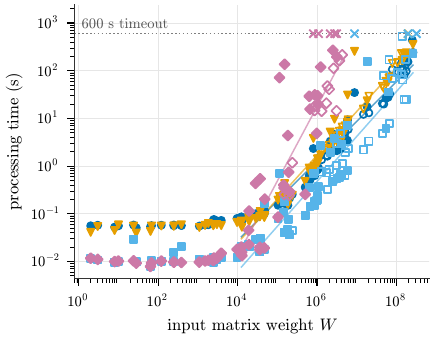}
\caption{Half-rate binary codes}
\label{fig:auts_codetables_gf2}
\end{subfigure}\hfill
\begin{subfigure}{0.49\linewidth}
\centering
\includegraphics[width=\linewidth]{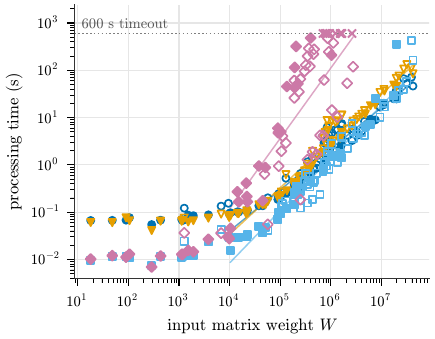}
\caption{Self-dual stabiliser codes}
\label{fig:auts_codetables_qecc}
\end{subfigure}

\vspace{0.2em}
\includegraphics[width=\linewidth]{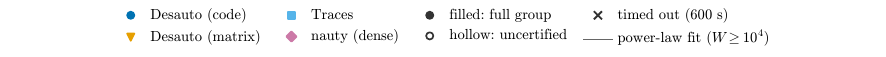}
\vspace{0.3em}

\begin{subfigure}{0.99\linewidth}
\centering
\small
\input{data/backends_summary.tex}
\caption{Summary table for both datasets with the following columns: \emph{Timeout/skipped}: runs terminated due to timeout / runs skipped (for nauty (dense), codes with more than $2\times10^5$ codewords were skipped).
\emph{Finished}: completed runs.
\emph{Order agrees}: finished runs where group order matches Desauto (code)'s. 
\emph{Time ratio}: geometric mean of processing time relative to Desauto (code) for codes that both finished (below 1 is faster), reported for smaller ($W<10^4$) and larger ($W\ge10^4$) input matrix weights $W$.
\emph{Slope}: least-squares slope of $\log t$ on $\log W$ over finished runs with $W \ge 10^4$. 
\emph{Peak memory}: maximum memory used by a finished run.
}
\label{tab:backends}
\end{subfigure}

\caption{Automorphism-finding benchmark for codetables.de datasets (99 half-rate binary codes with $w_2\le 24$ and 94 self-dual stabiliser codes with $w_2\le 20$). 
We plot processing time of each method versus the weight of the low-weight codewords matrix.
Desauto (code) is Leon's Desauto code automorphism method. The other methods find matrix automorphisms using Desauto (matrix), Traces and nauty (dense). The matrix and graph methods also enforce code preservation when $V$ does not span the code.
Each method was given the same input matrix consisting of up to two low-weight codeword classes for each code.
One run per method and code, one thread, 600~s timeout; nauty (dense) was not run for codes with more than $2\times10^5$ rows.
Lines on the charts are least-squares fits of $\log t$ on $\log W$ over the finished runs with $W \ge 10^4$; \Cref{tab:backends} gives each slope.}
\label{fig:auts_codetables}
\end{figure}

In \Cref{tab:backends} we benchmark the different automorphism-finding backends across the 94 self-dual stabiliser codes on codetables.de with $w_2\le 20$ ($3\le n\le 241$). We again see that nauty and Traces are more efficient for smaller codes with total matrix weight $W\le 10^4$.
For larger codes, Desauto (code) became more competitive and had the shallowest scaling slope. The only method unable to complete all 94 codes was nauty (dense), which completed 65 of the 94 codes.

\begin{figure}[H]
\centering
\begin{subfigure}{0.49\linewidth}
\centering
\includegraphics[width=\linewidth]{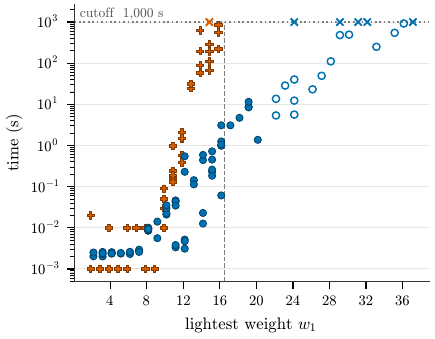}
\caption{Half-rate binary codes}
\label{fig:magma-gf2}
\end{subfigure}\hfill
\begin{subfigure}{0.49\linewidth}
\centering
\includegraphics[width=\linewidth]{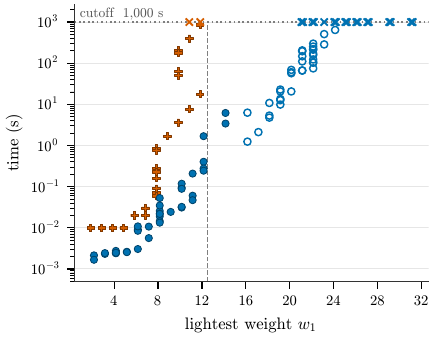}
\caption{Self-dual stabiliser codes}
\label{fig:magma-qecc}
\end{subfigure}

\vspace{0.2em}
\includegraphics[width=\linewidth]{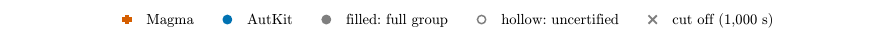}
\caption{Processing time to find automorphism groups versus codeword minimum weight $w_1$ (log scale; largest component minimum weight for direct sums), for Magma and AutKit's default procedure (\Cref{sec:default_procedure}: enumeration or Brouwer--Zimmermann certification where affordable, otherwise GE with pair scan at $\varepsilon=0.005$, $M=6$ followed by Desauto (code); 1000~s search cutoff).
The vertical dashed line marks the largest $w_1$ with Magma data ($n \le 83$, $w_1\le 16$ binary; $n \le 38$, $w_1\le 12$ stabiliser).}
\label{fig:magma}
\end{figure}

In \Cref{fig:magma-qecc} we compare end-to-end processing time of AutKit's default procedure (\Cref{sec:default_procedure}) versus Magma across 90 self-dual codes ($3\le n\le 254$), spanning all 36 small instances where Magma finished ($n\le 38$, $w_1\le 12$) together with larger instances up to $n=254$.
For codes in this dataset with non-trivial direct-sum decompositions, $w_1$ denotes the largest minimum weight among the component parts.
Magma was able to find the automorphism group of codes with $n\le 38$ ($w_1 \le 12$, 36 codes) before processing time became prohibitive.
The automorphism group generated by AutKit was certified and matched Magma in all 36 cases, while AutKit was able to calculate automorphism groups for much larger codes than Magma.

\subsection{Logical Subgroup Membership on Stabiliser Codes}
\begin{figure}[H]
    \centering
    \includegraphics[width=0.98\linewidth]{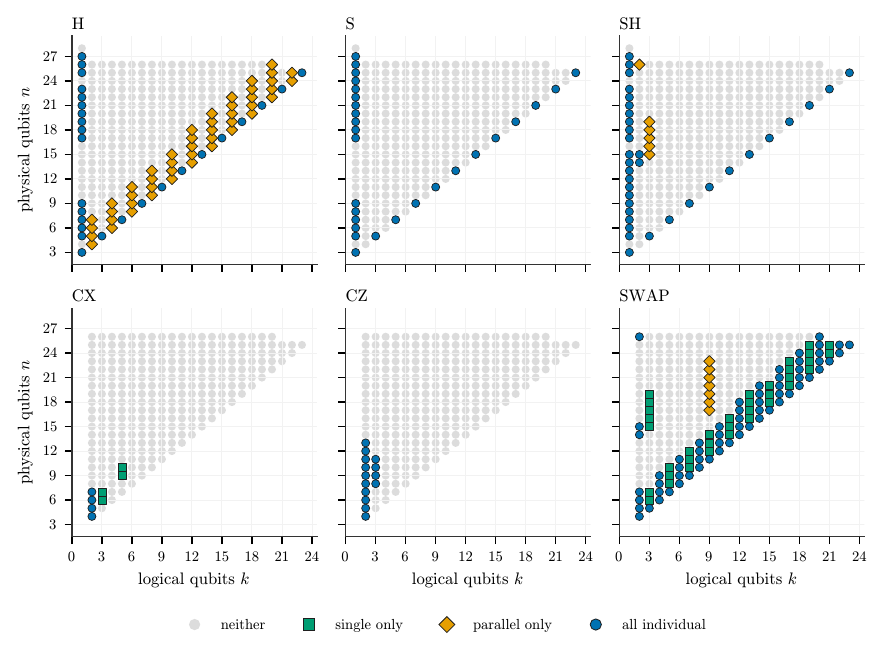}
    \caption{Logical gate availability for the 298 distinct best-known-distance codes from codetables.de ($n\le 28$, $1\le k\le n-2$; 272 codes with $2\le k\le n-2$ for the two-qubit gate panels), plotted against the number of logical qubits $k$ and physical qubits $n$.
    The panels show $H$, $S$, $SH$, $\mathrm{CX}$, $\mathrm{CZ}$ and $\mathrm{SWAP}$.
    Green squares (\emph{single only}) indicate gates acting on some but not all individual logical qubits or pairs,
    orange diamonds (\emph{parallel only}) indicate gates acting only simultaneously across all qubits or disjoint pairs, and blue circles (\emph{all individual}) indicate gates available on every logical qubit or pair individually. Grey dots (\emph{neither}) indicate that neither case was found.}
    \label{fig:codetable_gates}
\end{figure}

We now apply our method for checking logical subgroup membership to the best-known-distance stabiliser codes \cite{codetables}.
We focus on stabiliser codes with block size $n \le 28$ and $1\le k\le n-2$.
We first calculated the automorphism group for all codes.
For these small codes, low-weight codewords were generated by exhaustive or Brouwer--Zimmermann enumeration and the automorphism group found using Desauto (code), matching the automorphism group orders computed in Magma~\cite{Magma} in all cases.
We then used the method of \Cref{sec:logical_subgroups} to search for single- and two-qubit logical Clifford operators.
The results are set out in \Cref{fig:codetable_gates}.

We found that codes with $k=1$ (16 of 26 for $H$, 17 for $S$, matching the $k=1$ classification of \cite{autQEC}) and high-rate/low-distance codes with parameters $[[n,n-2,1]]$ for odd $5\le n\le 25$ had logical $H$ and $S$ operators for each logical qubit.
No other code in the dataset had logical $S$, while 35 codes had logical $SH$ on every qubit individually (and 6 more across all qubits in parallel). 
A wider range of 61 codes had logical SWAP between any two logical qubits.
There are 36 other codes, for example $[[11,7,2]], [[12,7,2]]$ and $[[13,9,2]]$, which have logical SWAP only between specific logical qubits (plus 7 in parallel only).
Very few codes had logical CX --- four $k=2$ codes ($4\le n\le 7$) on all pairs and four on specific pairs, notably $[[9,5,2]]$ which has logical $\mathrm{CX}_{0,1}$ and $\mathrm{CX}_{1,0}$ only. 
Logical CZ on every pair of logical qubits occurred on 14 codes ($k=2$ with $4\le n\le 13$, and $k=3$ with $8\le n\le 11$).
\subsection{Bivariate Bicycle Codes}
We benchmarked the nauty and Desauto automorphism-finding backends using a dataset of 20 bivariate bicycle codes from \cite{distance-finding} with lengths between 72 and 3024 qubits. This includes the codes from \cite{BB_IBM} and a selection of randomly generated codes.
Each code is first decomposed into indecomposable direct-sum components using the wreath-product method of \Cref{sec:basic_techniques}, and the input on each component is the two-block check matrix $H_2=\begin{bmatrix}H_X&0\\0&H_Z\end{bmatrix}$ with qubit-pair constraints (same-qubit column edges for nauty and Traces, and $B_2=[I_n|I_n]$ for Desauto) for finding the SWAP+$H$ automorphism group $A$ as set out in \Cref{sec:QECC_auts}.
Automorphisms and fold-transversal gates of bivariate bicycle codes have previously been studied in~\cite{autQEC,bbFolds}, with related polynomial constructions for generalised bicycle codes given in~\cite{gbFolds}. The $n=2\ell m$ qubits in a bivariate bicycle code can be mapped to elements $(t,i,j) \in \mathbb{Z}_2\times\mathbb{Z}_\ell\times \mathbb{Z}_m$.
There are $n$ canonical automorphisms generated by an $x$ translation $T_x: (t,i,j)\mapsto (t,i+1,j)$, a $y$ translation $T_y: (t,i,j)\mapsto (t,i,j+1)$ and a ZX-duality $T_{ZX}:(t,i,j)\mapsto (1-t,-i,-j)$.
In \Cref{tab:bivariate_bicycle}, we see that the automorphism group order is higher than $n$ in many cases. 
In four cases, the code can be written as the direct sum of two isomorphic indecomposable components. If one component has group $G$, the two copies have group $G\wr S_2$ of order $2|G|^2$.
In other cases, the methods find non-canonical automorphisms of the form
$(t,i,j)\mapsto (t,a_0i+a_1j+a_2t,b_0i+b_1j+b_2t)$, where $(i,j)\mapsto(a_0i+a_1j,b_0i+b_1j)$ is an invertible group automorphism of $\mathbb{Z}_\ell\times\mathbb{Z}_m$ (with $a_2\in\mathbb{Z}_\ell$, $b_2\in\mathbb{Z}_m$).
The index $|Q|$ of the canonical subgroup (extended by the wreath product on two-component codes) in $A$ is noted in \Cref{tab:bivariate_bicycle}. The non-canonical automorphisms found for the codes in this dataset may be useful for applying logical Clifford gates \cite{Grassl_Roetteler_2013} or automorphism ensemble decoding \cite{autDEC}.
We compare processing time for the nauty Traces and dense modes and the Desauto matrix and code modes in \Cref{tab:bivariate_bicycle}.
All methods completed all 20 codes up to $[[3024,4]]$ and gave the same automorphism group size. 
Traces was fastest on 19 of the 20 codes ($0.008\text{--}0.253$~s), including on all four two-component codes ($0.010\text{--}0.128$~s). At $n=72$ dense nauty and Traces both took about $0.0084$~s. At $n=3024$ Desauto (code) took $8.228$~s.

\begin{table}[H]
\centering
\small
\input{data/bivariate_bicycle.tex}
\caption{Processing times for four automorphism-finding backends for the bivariate bicycle dataset. 
Methods compared are nauty in Traces and dense modes and Leon
Desauto in matrix and code
mode.
The SWAP+$H$ automorphism group order $|A|$ and the index $|Q|$ of the canonical subgroup are noted for each code, together with the number of components in the direct sum decomposition (see \Cref{sec:basic_techniques}).}
\label{tab:bivariate_bicycle}
\end{table}

\subsection{Affine-Permutation (APM or Kasai) Codes}\label{sec:apm}
The affine-permutation (APM) codes of Kasai~\cite{kasai_codes} are CSS codes whose check matrices $H_X$ and $H_Z$ are built from $P\times P$ permutation blocks representing invertible affine maps $v\mapsto av+b\pmod P$ on $\mathbb Z_P$ ($\gcd(a,P)=1$).
Okada and Kasai~\cite{okadaKasaiCatalogue} construct a Hadamard-type fold-transversal gate for a related pair-partition code family. We study 13 instances selected from the code catalogue of~\cite{kasai_codes}, each built from a $3\times 12$ grid of $P\times P$ blocks ($n=12P$, $k=6P+4$, with $92\le P\le 768$ so $1104\le n\le 9216$).
We compute the SWAP+$H$ group $A$ preserving the defining check rows directly from the two-block check matrix (\Cref{sec:QECC_auts}) using Traces.
Even for the largest code ($n=9216$, $P=768$), Traces finds $A$ in $0.86$~s. A separate search using AutKit's default procedure (\Cref{sec:default_procedure}) certified $A$ to be the full SWAP+$H$ automorphism group on the 12 codes with $n\le 6912$ (within $5.3$~s, whereas certification on $n=9216$ exceeds a 30~s deadline).
We determine each group's algebraic structure and cross-check it with GAP's \texttt{StructureDescription} function~\cite{GAP4} (\Cref{tab:affine_permutation}).

\begin{table}[H]
\centering
\small
\setlength{\tabcolsep}{4pt}
\input{data/affine_permutation_groups.tex}
\caption{Check-row and fold-transversal logical groups of 13 affine-permutation codes from~\cite{kasai_codes} with block size $P$ ($n=12P$). We list the SWAP+$H$ automorphism group $A$, $P$, whether $A$ contains a ZX-duality, its order $|A|$, the automorphism logical group order $|L|$, and the fold-extended logical group order $|\braket{L,\mathrm{Fold}}|$. The final three columns give wall times for finding $A$ with Traces (\emph{Traces}), extracting physical and fold-transversal gate circuits from those generators (\emph{Gates}, excluding the Traces solve), and computing the logical group orders (\emph{Logical}).}
\label{tab:affine_permutation}
\end{table}

\paragraph{Automorphism group structure.}
Eight groups are cyclic, $C_m$, and five are dihedral, $C_m\rtimes C_2$ of order $2m$.
Labelling each qubit by $(\beta,v)\in\{0,\dots,11\}\times\mathbb Z_P$ (column block $\beta$ and within-block position $v$), the cyclic subgroup $C_m$ in every code is generated by one affine map $(\beta,v)\mapsto(\beta,\,cv+d\bmod P)$ where $\gcd(c,P)=1$ applied identically across all 12 blocks.
Such a map preserves the checks when $v\mapsto cv+d$ commutes with every constituent map $v\mapsto av+b$ of the construction, which holds precisely when
\begin{equation}
(c-1)\,b\equiv(a-1)\,d\pmod P.
\end{equation}
On all 13 codes, the solutions $(c,d)$ form a cyclic group of order $m$ equal to the cyclic subgroup of $A$.
For the five dihedral codes, $A$ additionally contains $m$ ZX-dualities combining a block-exchange involution on $\beta$ with a reflection $v\mapsto d'-v\pmod P$. Because conjugating $v\mapsto av+b$ by $v\mapsto d'-v$ preserves its slope $a$ while $H_Z$ uses inverse slopes $a^{-1}\bmod P$, a duality of this form requires that the construction slopes are closed under inversion modulo $P$.

\paragraph{Logical action.}
Computing the logical symplectic matrices in each code's CSS logical basis shows that the logical action is faithful ($|L|=|A|$).
Sector-preserving elements ($C_m$) act as logical CNOT circuits $\mathrm{diag}(E,E^{-T})$ for $E\in\GL_k(\F)$, while the $m$ ZX-dualities exchange logical $X$ and $Z$ as transversal $H^{\otimes k}$ followed by a CNOT circuit.
For the five dihedral codes ($A\cong C_m\rtimes C_2$, $m$ even), the $m$ fixed-point-free ZX-duality reflections split into two conjugacy classes and yield four pure two-qubit fold layers (two $\mathrm{CZ}$ and two $\mathrm{XCX}$, stabilised by Pauli corrections).
Closing their upper- and lower-triangular logical blocks under conjugation by $L$ generates the degree-$2$ special linear group over the binary cyclic group ring, $\braket{L,\mathrm{Fold}}\cong\mathrm{SL}_2(\F[x]/(x^m+1))$ ($2\times 2$ block-circulant matrices of determinant $1$ over $\F[x]/(x^m+1)$), expanding the realisable logical Clifford group from $|L|=2m\le 128$ to between $8.60\times 10^{26}$ ($[[1440,724]]$) and $4.71\times 10^{57}$ ($[[2304,1156]]$).

\subsection{Graph and Code Automorphisms for qLDPC Codes}\label{sec:qldpc}
In general, the check matrix of a quantum LDPC code is not guaranteed to be a complete set of low-weight checks.
In these cases, there may be code automorphisms which are not Tanner graph automorphisms. 
To find the full automorphism group, we use the heuristic methods of \Cref{sec:low_weight_codewords} to find a set of low-weight codeword classes which span the code, then find the automorphisms of this larger set.
In \Cref{tab:automorphism_search} we give examples of qLDPC codes for which we find code automorphism groups strictly larger than the Tanner graph automorphism group within $0.010\text{--}0.580$~s total wall time (random-GE sampling to saturation followed by Traces, compared with $0.002\text{--}0.018$~s for the Tanner graph solve alone).  

\begin{table}[H]
\centering
\small
\input{data/css_search_orders.tex}
\caption{Clustered-cyclic QGPU \cite{gu2026qgpuparallellogicquantum} and quantum Tanner \cite{quantum_tanner} qLDPC codes where the code automorphism group is larger than the Tanner graph automorphism group (under SWAP-transversal local Cliffords for QGPU and SWAP+$H$ for quantum Tanner codes).  
Code automorphism groups are found by generating low-weight codeword classes using the heuristic methods of \Cref{sec:low_weight_codewords} (certified as the full group on all seven codes).
The final two columns report wall times for computing the Tanner graph automorphism group directly on the defining check matrix with Traces (\emph{Tanner graph}) and the total end-to-end time of the heuristic method, comprising random-GE low-weight sampling to saturation ($\varepsilon=0.005$, $M=6$) followed by Traces (\emph{Heuristic total}).} 
\label{tab:automorphism_search}
\end{table}

\subsection{Detector Error Models}\label{sec:dem}
\textbf{Detector error models} (DEMs) are used to model errors in noisy quantum circuits~\cite{Gidney2021stimfaststabilizer,Derks2025designingfault}.
We represent the effects of errors in a DEM by a binary matrix whose rows are \emph{detectors} --- parities of measurement outcomes that are deterministic in the absence of noise --- and whose columns correspond to independent error mechanisms with associated probabilities.
Any sum of detectors is a detector, so we can think of this matrix as a generator matrix for a binary linear code.

\begin{figure}[H]
    \centering
    \begin{subfigure}[t]{0.49\linewidth}
        \centering
        \includegraphics[width=\linewidth]{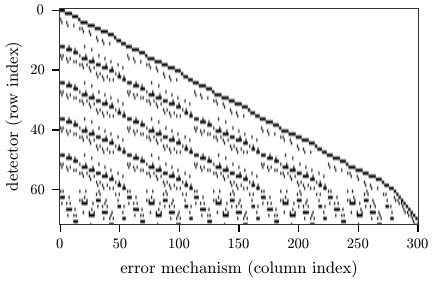}
        \caption{}
        \label{fig:surface-d5-syndrome-dem}
    \end{subfigure}
    \hfill
    \begin{subfigure}[t]{0.49\linewidth}
        \centering
        \includegraphics[width=\linewidth]{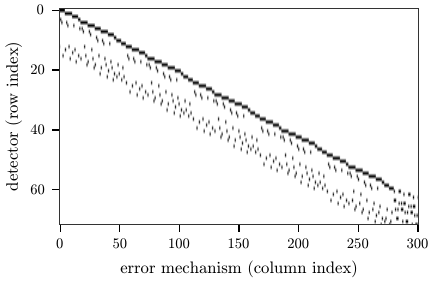}
        \caption{}
        \label{fig:surface-d5-detector-dem}
    \end{subfigure}

    \caption{%
        Detector-matrix recovery for a distance-$5$ surface-code
        $Z$-basis memory experiment, using only $Z$ syndromes.
        \textbf{(a)} Matrix of the detector error model obtained by
        treating each $Z$ syndrome and final check parity as a detector.
        \textbf{(b)} We recover a set of low-weight detectors by applying
        Stern's method to the matrix in~(a).
    }
    \label{fig:surface-d5-dem-recovery}
\end{figure}

Using a low-weight basis for the error model can improve the efficiency of decoding~\cite{Delfosse2023spacetime,Higgott2025sparseblossom,Derks2025designingfault,ldpc_decoders}. Low-weight spacetime checks have also been studied for error detection~\cite{martielSpacetime}.
The heuristic search methods for low-weight vectors of \Cref{sec:low_weight_codewords} can be used to find such a basis, although the weight need not be minimal.
In \Cref{fig:surface-d5-dem-recovery} we use five rounds of Stim's distance-$5$ rotated surface-code $Z$ memory. We set the probabilities of depolarisation after Clifford gates, flips before measurement and flips after reset to $0.001$ each.
We start with the individual $Z$-check syndromes and final data parities. Stern's method recovers the same 72 detector measurement sets as Stim's $Z$ sector, up to ordering. Twelve use a single input row and 60 combine two rows.

Two DEMs define the same error model if and only if the binary linear codes they generate are the same up to permutations of the columns (error mechanisms).
Our methods can be used to determine this --- we first generate two matrices whose rows are low-weight vector classes which span the error model.
We then check if the two matrices are equivalent up to column permutations using a graph isomorphism method.

\section{Conclusion and Outlook}\label{sec:conclusion}
In this work, we have presented exact and heuristic methods for finding the automorphism group of binary linear and quantum stabiliser codes.
In the two benchmark comparisons with Magma, our methods certified all available reference orders and returned verified subgroups for larger codes where certification was impractical.
These methods involve finding classes of low-weight codewords, and these techniques are also useful for finding low-weight sets of detectors for detector error models.
For quantum stabiliser codes, we demonstrate algorithms for determining a strong generating set for the group of logical actions --- making it straightforward to calculate the order of the group and test whether it contains a desired logical action --- and show how involutive automorphisms yield fold-transversal gates that can substantially enlarge the realisable logical Clifford group. These stabiliser-chain techniques can be applied to any subgroup of the Clifford group and potentially have wide application.
We apply our techniques to large qLDPC codes and show that automorphism groups can be calculated even for very large codes, and that the methods for logical group analysis also have favourable runtime.

Our fast techniques for finding and analysing code automorphisms should accelerate the search for high-rate qLDPC codes with large and useful automorphism groups targeted for specific parts of the computation \cite{yang2026spacetimeefficienthardwarecompatiblecomplexquantum}.
Our analysis of best-known-distance codes \cite{codetables} suggests that targeted gates become more and more rare as we move towards high-rate, high-distance codes.
It would be interesting to see if specific subgroups are enough for useful computation primitives \cite{koh2026achievinglimitsautomorphismgates} and how these could be combined with measurement- or teleportation-based approaches.

{\bf \em Acknowledgments:--}
SK is supported by the EPSRC Grant UKRI1224.
MW is supported by the EPSRC [grant number EP/W032635/1 and EP/S005021/1] and  Innovate UK [grant number 10179725].
\medskip

\noindent\textbf{AI assistance.} During the preparation of this work, the authors used OpenAI Astra 6.0 and Google Gemini Carbon to assist with language editing and code review. After using these tools, the authors reviewed, verified, and edited the content as needed and take full responsibility for the final publication.

\bibliographystyle{plainnat}
\bibliography{references}

\appendix
\crefalias{section}{appendix}
\crefalias{subsection}{appendix}
\section{Further Details on Automorphism-Finding Algorithms}
\subsection{Automorphisms via Spanning Set of Low-Weight Codewords}\label{app:low_weight_auts}
Here we set out the spanning-set method of \Cref{sec:spanning_set} for finding code automorphisms explicitly.
\begin{algorithm}[H]
\caption{Spanning set of low-weight codewords}\label{alg:spanning_set}
\begin{algorithmic}[1]
\Require Generator matrix $G$ of a binary linear code
\Ensure Matrix $V$ whose rows are the complete weight classes $G_{w_1},\ldots,G_{w_m}$ with $\braket{V}=\braket{G}$
\State Enumerate all non-zero codewords of $\braket{G}$, grouped into weight classes $G_{w_1},\ldots,G_{w_t}$ with $0<w_1<\cdots<w_t$
\State $m\gets 0$;\quad $V\gets\emptyset$
\While{$m < t$ and $\braket{V} \ne \braket{G}$}
  \State $m\gets m+1$
  \State Append all codewords in $G_{w_m}$ as rows of $V$
\EndWhile
\State \Return $V$
\end{algorithmic}
\end{algorithm}
\subsection{Leon's Algorithm}\label{app:leon}
The main steps in Leon's algorithm (see \Cref{sec:leon}) are as follows:
\begin{enumerate}
    \item Break $V$ into smaller automorphism-invariant subsets $V_i$ using an invariant based on comparing pairs of vectors from $V$ component-wise; 
    \item Use the $V_i$ to break pairs and triples of columns into equivalence classes $\mathcal{I}_V$ --- these must be preserved by code automorphisms;
    \item Calculate a \textbf{coordinate base} $B = (b_1, \ldots, b_t)$ --- this is a set of coordinates whose images under a code automorphism fully define the automorphism. The images of the base can be extended to define a permutation on the complete set of indices. 
    The $\mathcal{I}_V$ invariant is used to find a coordinate base which is as small as possible;
    \item Let $A^{(i)}$ be the subgroup of $\Aut(\braket{G})$ which stabilises $(b_1, \ldots, b_{i})$. We construct a \textbf{stabiliser chain} $\{\id\} = A^{(t)} \le A^{(t-1)} \le \cdots \le A^{(0)} = \Aut(\braket{G})$ by finding generator sets $U_i\subseteq A^{(t-i)}$ fixing $(b_1, \ldots, b_{t-i})$ so that $A^{(t-i)} = \braket{U_1\cup\cdots\cup U_i}$;
    \item We find $U_1$ by fixing $(b_1, \ldots,b_{t-1})$ and iterating through all possible images of $b_t$, excluding those which do not satisfy the $\mathcal{I}_V$ invariants. 
    We then extend to a permutation on all indices and check if this gives a valid automorphism;
    \item We then construct $U_2$ by fixing $(b_1, \ldots,b_{t-2})$ and considering all possible images of $b_t$ and $b_{t-1}$. The algorithm uses a backtracking strategy to efficiently prune combinations which do not satisfy the $\mathcal{I}_V$ invariants and/or cannot be extended to valid automorphisms;
    \item Continue until we have a \textbf{strong generating set} $\mathcal{S}=U_1\cup\cdots\cup U_t$ satisfying $\braket{\mathcal{S}} = \Aut(\braket{G})$.
\end{enumerate}

Source code for Leon's algorithm is available in the GUAVA GAP package \cite{guava,GAP4}.

\section{Additional Details on Random Information-Set Algorithms}\label{sec:isd_appendix}

\subsection{Random Information-Set Algorithm}
We first set out the random information-set algorithm of \Cref{sec:information_set} in detail:
\begin{algorithm}[H]
\caption{Random information-set algorithm}\label{alg:RIS}
\begin{algorithmic}[1]
\Require Generator matrix $G$ of length $n$, classes $m>0$, iterations $T$
\Ensure The $m$ lowest non-zero weight classes $V_{w_1},\ldots,V_{w_m}$ found, or fewer if fewer occur
\State Initialise empty class sets $V_w\gets\emptyset$ for $w=1,\ldots,n$
\For{$t=1,\ldots,T$}
  \State Draw a uniformly random column permutation $\pi\in S_n$
  \State Compute the reduced row echelon form $R$ of $G$ in column order $\pi$, expressed in the original coordinates
  \For{each non-zero row $r$ of $R$}
    \State $V_{\wt(r)}\gets V_{\wt(r)}\cup\{r\}$
  \EndFor
  \State Keep the $m$ lowest non-empty class sets $V_w$ and clear all others
\EndFor
\State \Return the retained non-empty sets $V_w$
\end{algorithmic}
\end{algorithm}

    \subsection{Lee--Brickell Pair Scan}\label{sec:lee_brickell}
    In the basic random information-set algorithm (\Cref{sec:information_set}), reducing the generator matrix to systematic form $R=[I_r\mid A]$ on a random
    information set $I$ of size $r=\rank(G)$ yields only codewords $c$ with $\wt(c|_I)=1$ (row $i$ is the unique codeword restricting to the $i$th unit vector on $I$).
    A word whose support strictly contains another non-zero codeword's support can never appear as a single row of $R$.

    Following Lee and Brickell~\cite{LeeBrickell1988} with $p=2$, each elimination can be followed by a \textbf{pair scan} testing all $\binom{r}{2}$ sums $R_i\oplus
    R_j$ ($1\le i<j\le r$), which are the codewords satisfying $\wt(c|_I)=2$ (each produced at most once per trial).
    For a codeword of weight $w$ in length $n$ under a uniformly drawn $r$-subset $I$, the relative yield of pairs to single rows is
    \begin{equation}
    \frac{\Pr(\wt(c|_I)=2)}{\Pr(\wt(c|_I)=1)} = \frac{(w-1)(r-1)}{2(n-w-r+2)}
    \end{equation}
    whenever the denominator probability is positive. This is a model for estimating the gain. Greedy elimination need not sample information sets uniformly.
    For $r=2m$ paired pivots, model the selected qubits as a uniform $m$-subset of $n$ and the non-zero Pauli axes as independent and uniform. If $P_j$ is the probability of meeting the weight-$w$ support in $j$ qubits, the probabilities of one and two non-zero pivot bits are $2P_1/3$ and $P_1/3+4P_2/9$. Their ratio (two to one) is
    $\frac12+\frac{(w-1)(m-1)}{3(n-w-m+2)}$.
    AutKit compares the estimated gain with the cost of testing $\binom{r}{2}$ pairs. When enabled, the scan offers at most $r$ qualifying pairs per trial in index order.

\subsection{Canteaut--Chabaud Information-Set Walk}\label{sec:cc_walk}

The information-set method of \Cref{alg:RIS} calculates a new systematic form by Gaussian elimination at each iteration. 
This cost can be reduced by updating the current information set instead. The Canteaut--Chabaud method exchanges a pivot column with a non-pivot column and restores systematic form using row additions \cite{CanteautChabaud}. We refer to this single-exchange update as CC1 (GE+CC1 when paired with random information-set elimination), and it can be used with either random information-set generation or Stern's algorithm.

Suppose that $R$ is systematic on the columns $b_1,\ldots,b_r$. Choose a non-pivot column $f$ and a row $j$ such that $R_{jf}=1$. For every other row $i$ with $R_{if}=1$, add row $j$ to row $i$. Column $f$ then becomes the $j$th unit vector. The pivot columns other than $b_j$ are unchanged, so replacing $b_j$ by $f$ gives a new information set. Since the calculation uses only row additions, the updated matrix generates the same code.

\begin{algorithm}[H]
\caption{One Canteaut--Chabaud information-set update}\label{alg:cc1}
\begin{algorithmic}[1]
\Require Matrix $R$ systematic on pivot columns $b_1,\ldots,b_r$
\Ensure A systematic matrix for the same code and an updated pivot list
\State Choose a non-zero non-pivot column $f$
\State Choose $j$ such that $R_{jf}=1$
\For{each $i\ne j$ with $R_{if}=1$}
  \State $R_i\gets R_i\oplus R_j$
\EndFor
\State Replace $b_j$ by $f$ in the pivot list; $b_j$ becomes non-pivot
\State \Return $R$ and the updated pivot list
\end{algorithmic}
\end{algorithm}

Each column exchange requires at most $r$ row additions ($O(rn)$ bit operations), compared with $O(r^2 n)$ bit operations to recompute a systematic form from scratch by Gaussian elimination. 

Successive information sets differ in only one coordinate, so the vectors found in consecutive iterations are correlated. We therefore restart periodically from an independently chosen column ordering. When the search stops because no new retained vectors have been found, AutKit also performs independent full-RREF iterations to check this stopping condition. If these find further vectors, the walk resumes from a new systematic form. This reduces the effect of correlation on the stopping rule, although absence of new vectors does not establish that every vector in a weight class has been found.

\subsection{Stern's Algorithm}\label{sec:stern}
Stern's algorithm \cite{Stern} is a refinement of the information-set method of \Cref{sec:information_set} which increases the likelihood of finding low-weight codewords. As before, we first choose a column ordering and calculate a systematic form of the generator matrix. Rather than retaining only individual rows, Stern's algorithm also considers sums of rows. These sums are selected so that they vanish on a chosen set of non-pivot columns, increasing the chance of obtaining a low-weight codeword.

Let $r=\rank(G)$ and write the systematic generator matrix as $R=[I_r\mid A]$, with pivot columns listed first. Divide the row indices into two disjoint sets $I_1$ and $I_2$, and choose a set $J$ of $\ell$ columns from $A$, referred to as the \textbf{window}. We form one list from sums of $p_1$ rows indexed by $I_1$ and a second list from sums of $p_2$ rows indexed by $I_2$. For subsets $U_1\subseteq I_1$ and $U_2\subseteq I_2$, write

\begin{equation}
 s_{U_1}=\bigoplus_{i\in U_1}R_i,\qquad s_{U_2}=\bigoplus_{i\in U_2}R_i.
\end{equation}

If $s_{U_1}$ and $s_{U_2}$ agree on the window, their sum is zero on these columns:

\begin{equation}
 s_{U_1}|_J=s_{U_2}|_J\quad\Longrightarrow\quad
 c=s_{U_1}\oplus s_{U_2}\in\braket{G},\qquad c|_J=0.
\end{equation}
The vector $c$ has $p_1+p_2$ non-zero pivot entries, since the two sets of row indices are disjoint. Its remaining weight is determined by the entries outside the window. We therefore calculate the weight of each such vector and retain it if it belongs to one of the lowest weight classes found.

The restrictions $s_{U_1}|_J$ are stored as keys in a table. Each sum from the second list is then compared with the entries having the same key, rather than with the complete first list. All sums with a given key are retained, as different pairs can give different codewords. The main steps are given in \Cref{alg:stern}.

\begin{algorithm}[H]
\caption{Stern generation of low-weight vectors}\label{alg:stern}
\begin{algorithmic}[1]
\Require $G$, iterations $T$, classes $m>0$, subset sizes $p_1,p_2\ge 1$, window size $\ell$
\Ensure The $m$ lowest non-zero weight classes found, or fewer if fewer occur
\State Initialise separate class sets $V_w$
\For{$t=1,\ldots,T$}
  \State Choose a column ordering and calculate $R=[I_r\mid A]$
  \State Divide the row indices into disjoint sets $I_1,I_2$
  \State Add the non-zero rows of $R$, in original coordinates, to their class sets
  \For{each chosen length-$\ell$ window $J$ in $A$}
    \State Initialise an empty table $D$
    \For{each $U_1\subseteq I_1$ with $|U_1|=p_1$}
      \State $s_{U_1}\gets\bigoplus_{i\in U_1}R_i$
      \State Append $U_1$ to the list $D[s_{U_1}|_J]$
    \EndFor
    \For{each $U_2\subseteq I_2$ with $|U_2|=p_2$}
      \State $s_{U_2}\gets\bigoplus_{i\in U_2}R_i$
      \For{each $U_1$ in $D[s_{U_2}|_J]$}
        \State $c\gets(\bigoplus_{i\in U_1}R_i)\oplus s_{U_2}$
        \State Express $c$ in the original coordinates and add it to $V_{\wt(c)}$
      \EndFor
    \EndFor
  \EndFor
  \State Keep the $m$ lowest non-empty class sets and clear all others
\EndFor
\State \Return the retained sets $V_w$
\end{algorithmic}
\end{algorithm}

For example, consider
\begin{equation}
 R=\left[\begin{array}{cccc|cccc}
 1&0&0&0&1&1&0&1\\
 0&1&0&0&0&1&1&0\\
 0&0&1&0&1&1&1&1\\
 0&0&0&1&1&0&0&1\\
 \end{array}\right].
\end{equation}
Take $I_1=\{1,2\}$, $I_2=\{3,4\}$ and $p_1=p_2=1$, with $\ell=2$ and columns five and six as the window $J=\{5,6\}$. Rows one and three both restrict to $11$ on this window. Adding these rows gives $1010\,0010$, which is a codeword of weight three. Repeating the construction with other column orderings and windows gives further codewords.

If the two row sets have sizes $r_1$ and $r_2$, the lists contain
\begin{equation}
 N_1=\binom{r_1}{p_1},\qquad N_2=\binom{r_2}{p_2}
\end{equation}
entries. Assuming independent, uniformly distributed window restrictions, the expected number of matching pairs is $N_1N_2/2^\ell$. A larger window reduces this number but also restricts the vectors which can be found in a given iteration. Increasing $p_1$ and $p_2$ allows more rows to be combined, at the cost of larger lists. 
By default, AutKit uses $p_1=p_2=1$ and $\ell=12$.
The work in each iteration consists of Gaussian elimination, construction of the lists and calculation of the codewords obtained from matching pairs. The uniform estimate need not describe the window restrictions of a structured code.

\section{Stabiliser Chains and the Schreier--Sims Algorithm}\label{app:schreier_sims}

This appendix summarises how the strong generating set $\mathcal{S}$ and constrained orbits $\Delta_i$ used in \Cref{subsubsec:schreier_sims} are constructed via the Schreier--Sims algorithm~\cite{sims1970,seress2003,holt2005handbook}, both for logical symplectic matrix groups $L\le\Sp(2k,2)$ acting on non-zero Pauli vectors $\F^{2k}\setminus\{0\}$ ($v\mapsto vF$) and for physical permutation groups $A\le S_N$ acting on coordinates ($x\mapsto x^a$).

Let $B=(b_1,\ldots,b_t)$ be a base for a group $L$ acting on the right on a domain $D$ (writing the action as $(x,g)\mapsto xg$, i.e.\ matrix multiplication $vF$ for $L\le\Sp(2k,2)$ with $D=\F^{2k}\setminus\{0\}$, $B=(e_1,\ldots,e_{2k})$, $t=2k$, and coordinate image $x^a$ for $A\le S_N$), so that only the identity fixes every $b_i$.
Given a candidate generating set $\mathcal{S}\subseteq L$, let $\mathcal{S}^{(i-1)}=\{g\in\mathcal{S}: b_1 g=b_1,\ldots,b_{i-1} g=b_{i-1}\}$ denote the generators currently fixing the first $i-1$ base points, and form the basic orbit $\Delta_i=\{b_i g : g\in\braket{\mathcal{S}^{(i-1)}}\}$ together with witness elements (transversal representatives) $T_{i,v}\in\braket{\mathcal{S}^{(i-1)}}$ satisfying $b_i T_{i,v}=v$ for each $v\in\Delta_i$ ($T_{i,b_i}=\id$).

By Schreier's lemma, $\braket{\mathcal{S}^{(i-1)}}\cap L^{(i)}$ is generated by the \textbf{Schreier generators}
\begin{equation}
 Y = T_{i,v}\,g\,T_{i,vg}^{-1},\qquad v\in\Delta_i,\quad g\in\mathcal{S}^{(i-1)}.
\end{equation}
Because $b_i(T_{i,v}g)=vg=b_i T_{i,vg}$, each $Y$ fixes $b_1,\ldots,b_i$ and therefore belongs to $L^{(i)}$.
To test whether $\mathcal{S}^{(i)}$ already generates all such elements, each $Y$ is sifted (\Cref{alg:sift}) through the deeper levels $i+1,\ldots,t$ of the current chain.
If a non-identity residual remains, it is adjoined to $\mathcal{S}$ and the affected orbits and witnesses are recomputed. When every Schreier generator sifts to the identity across all levels, $\mathcal{S}$ is a complete strong generating set satisfying $L^{(i-1)}=\braket{\mathcal{S}^{(i-1)}}$ for all $i=1,\ldots,t$ (\Cref{alg:schreier}).

\begin{algorithm}[H]
\caption{Schreier--Sims construction of a strong generating set}\label{alg:schreier}
\begin{algorithmic}[1]
\Require Generators $\{F_1,\ldots,F_s\}$ for $L$ and a base $B=(b_1,\ldots,b_t)$
\Ensure Complete strong generating set $\mathcal{S}$, basic orbits $\Delta_1,\ldots,\Delta_t$, and witnesses $T_{i,v}$
\State $\mathcal{S}\gets\{F_1,\ldots,F_s,F_1^{-1},\ldots,F_s^{-1}\}$
\Repeat
  \State Compute $\Delta_i$ and witnesses $T_{i,v}$ from $\mathcal{S}^{(i-1)}$ for $i=1,\ldots,t$
  \State $\mathrm{added}\gets\mathrm{false}$
  \For{$i=1,\ldots,t$, $v\in\Delta_i$, and $g\in\mathcal{S}^{(i-1)}$}
    \State $Y\gets T_{i,v}\,g\,T_{i,vg}^{-1}$ \Comment{fixes $b_1,\ldots,b_i$}
    \State Sift $Y$ through levels $i+1,\ldots,t$ of the current chain
    \If{a non-identity residual $R\neq\id$ remains}
      \State $\mathcal{S}\gets\mathcal{S}\cup\{R,R^{-1}\}$
      \State $\mathrm{added}\gets\mathrm{true}$;\quad \textbf{break}
    \EndIf
  \EndFor
\Until{$\mathrm{added}=\mathrm{false}$}
\State \Return $\mathcal{S}$, $(\Delta_i)_{i=1}^t$, and $(T_{i,v})$
\end{algorithmic}
\end{algorithm}

\paragraph{Complexity and group intersections.}
Because witnesses are stripped on the right during sifting, they appear in reverse order in $F=T_t\cdots T_1$.
For $2k\times 2k$ binary symplectic matrices, sifting performs at most $2k$ matrix multiplications, so each membership and synthesis query takes $O(k^4)$ bit operations once the chain is built.
Chain construction scales with the basic orbit sizes $|\Delta_i|$ and $|\mathcal{S}|$, which remain small on typical code automorphism groups even when $|L|$ is very large (though in the worst case $\Delta_1$ can reach all $4^k-1$ non-zero logical Paulis, as for $L=\Sp(2k,2)$).

Finally, the same stabiliser-chain machinery computes intersections of physical permutation groups (such as $\Aut(\braket{H_X})\cap\Aut(\braket{H_Z})$ and $\Aut(\braket{H_3})\cap\Aut(\braket{B_3})$ in \Cref{sec:QECC_auts}).
If every generator of $A$ lies in $A'$, then $A\cap A'=A$; otherwise, merely filtering generators of $A$ that lie in $A'$ can miss the intersection (for example, two transpositions generate $S_3$, neither lies in $A_3$, yet their product does), so $A\cap A'$ is computed via backtrack search over a joint stabiliser chain for $A$ and $A'$~\cite{holt2005handbook}.

\end{document}

%% file: data/saturation_summary.tex
\begin{tblr}{colspec={l *{6}{c}}, hlines, vlines, rowsep=1pt, colsep=4pt, row{1}={c, m}}
{Method} & {Capped} & {Saturated} & {Incomplete} & {Median\\time (s)} & {Time ratio\\$w_1<16$} & {Time ratio\\$w_1\ge16$} \\
\SetCell[c=7]{l} \emph{Half-rate binary codes} & & & & & & \\
GE & 15 & 16 & 0 & 1.09 & 1 & 1 \\
GE+CC1 & 14 & 17 & 0 & 4.79 & 3.16 & 3.89 \\
Stern & 16 & 15 & 0 & 8.58 & 7.78 & 11.60 \\
\SetCell[c=7]{l} \emph{Self-dual stabiliser codes} & & & & & & \\
GE & 16 & 41 & 0 & 92.3 & 1 & 1 \\
GE+CC1 & 24 & 33 & 0 & 147 & 3.59 & 3.94 \\
Stern & 33 & 24 & 0 & 71.1 & 6.27 & 7.00 \\
\end{tblr}

%% file: data/backends_summary.tex
\begin{tblr}{colspec={l *{7}{c}}, hlines, vlines, rowsep=1pt, colsep=4pt, row{1}={c, m}}
{Method} & {Timeout/\\skipped} & {Finished} & {Order\\agrees} & {Time ratio\\$W<10^4$} & {Time ratio\\$W\ge10^4$} & {Slope\\$W\ge10^4$} & {Peak memory\\(GiB)} \\
\SetCell[c=8]{l} \emph{Half-rate binary codes} & & & & & & & \\
Desauto (code) & -- & 99 & 99 & 1 & 1 & 0.83 & 5.7 \\
Desauto (matrix) & 1/0 & 98 & 98 & 0.89 & 1.42 & 0.92 & 13.0 \\
Traces & 3/0 & 96 & 96 & 0.19 & 0.41 & 0.94 & 16.1 \\
nauty (dense) & 5/31 & 63 & 63 & 0.18 & 5.77 & 1.56 & 3.8 \\
\SetCell[c=8]{l} \emph{Self-dual stabiliser codes} & & & & & & & \\
Desauto (code) & -- & 94 & 94 & 1 & 1 & 0.87 & 2.0 \\
Desauto (matrix) & -- & 94 & 94 & 0.82 & 1.38 & 0.99 & 5.3 \\
Traces & -- & 94 & 94 & 0.18 & 0.57 & 1.11 & 9.5 \\
nauty (dense) & 11/18 & 65 & 65 & 0.20 & 19.46 & 1.49 & 1.1 \\
\end{tblr}

%% file: data/bivariate_bicycle.tex
\sisetup{group-separator={,}, group-minimum-digits=5}
\begin{tabular}{%
  l
  S[table-format=1.0]
  S[table-format=7.0]
  S[table-format=2.0]
  S[table-format=1.3]
  S[table-format=1.3]
  S[table-format=1.3]
  S[table-format=1.3]
}
\toprule
{Code} & {Components} & {$|A|$} & {$|Q|$} &
  \multicolumn{2}{c}{nauty} & \multicolumn{2}{c}{Desauto} \\
\cmidrule(lr){5-6} \cmidrule(lr){7-8}
{} & & & & {Traces (s)} & {Dense (s)} & {Matrix (s)} & {Code (s)} \\
\midrule
$[[72,12]]$ & 1 & 864 & 12 & 0.008 & 0.008 & 0.013 & 0.012 \\
$[[90,8]]$ & 1 & 360 & 4 & 0.008 & 0.009 & 0.014 & 0.012 \\
$[[108,8]]$ & 1 & 216 & 2 & 0.008 & 0.010 & 0.017 & 0.012 \\
$[[144,12]]$ & 1 & 288 & 2 & 0.008 & 0.011 & 0.020 & 0.026 \\
$[[216,8]]$ & 2 & 23328 & 1 & 0.010 & 0.012 & 0.019 & 0.014 \\
$[[288,12]]$ & 1 & 1728 & 6 & 0.013 & 0.026 & 0.050 & 0.075 \\
$[[360,12]]$ & 1 & 720 & 2 & 0.014 & 0.020 & 0.067 & 0.113 \\
$[[576,8]]$ & 1 & 576 & 1 & 0.019 & 0.036 & 0.156 & 0.289 \\
$[[648,4]]$ & 1 & 648 & 1 & 0.022 & 0.050 & 0.178 & 0.307 \\
$[[756,16]]$ & 1 & 756 & 1 & 0.026 & 0.056 & 0.231 & 0.436 \\
$[[864,4]]$ & 1 & 864 & 1 & 0.032 & 0.069 & 0.323 & 0.657 \\
$[[1080,4]]$ & 1 & 1080 & 1 & 0.043 & 0.105 & 0.477 & 1.153 \\
$[[1152,4]]$ & 1 & 1152 & 1 & 0.045 & 0.124 & 0.562 & 1.135 \\
$[[1296,4]]$ & 1 & 1296 & 1 & 0.062 & 0.156 & 0.664 & 1.619 \\
$[[1728,4]]$ & 1 & 1728 & 1 & 0.096 & 0.307 & 1.208 & 3.385 \\
$[[2016,8]]$ & 2 & 2032128 & 1 & 0.081 & 0.132 & 0.452 & 1.034 \\
$[[2160,8]]$ & 1 & 2160 & 1 & 0.143 & 0.551 & 1.821 & 4.545 \\
$[[2520,8]]$ & 2 & 3175200 & 1 & 0.116 & 0.211 & 0.673 & 1.259 \\
$[[2592,8]]$ & 2 & 3359232 & 1 & 0.128 & 0.225 & 0.736 & 2.007 \\
$[[3024,4]]$ & 1 & 3024 & 1 & 0.253 & 1.271 & 4.063 & 8.228 \\
\bottomrule
\end{tabular}

%% file: data/affine_permutation_groups.tex
\sisetup{group-separator={,}, group-minimum-digits=5}
    \begin{tabular}{%
      l
      l
      S[table-format=3.0]
      c
      S[table-format=3.0]
      S[table-format=3.0]
      r
      S[table-format=1.3]
      S[table-format=1.3]
      S[table-format=2.3]
    }
    \toprule
    {Code} & {$A$} & {$P$} & {ZX-duality} & {$|A|$} & {$|L|$} & {$|\langle L,\mathrm{Fold}\rangle|$} & {Traces (s)} & {Gates (s)} & {Logical (s)} \\
    \midrule
    $[[1104,556]]$ & $C_{46}\rtimes C_2$ & 92 & {$\checkmark$} & 92 & 92 & $2.61\times 10^{41}$ & 0.026 & 1.095 & 0.544 \\
    $[[1152,580]]$ & $C_{32}\rtimes C_2$ & 96 & {$\checkmark$} & 64 & 64 & $5.94\times 10^{28}$ & 0.027 & 1.202 & 0.405 \\
    $[[1296,652]]$ & $C_{18}$ & 108 & {$\times$} & 18 & 18 & 18 & 0.028 & 0.153 & 0.089 \\
    $[[1440,724]]$ & $C_{30}\rtimes C_2$ & 120 & {$\checkmark$} & 60 & 60 & $8.60\times 10^{26}$ & 0.032 & 1.818 & 0.595 \\
    $[[1512,760]]$ & $C_{42}$ & 126 & {$\times$} & 42 & 42 & 42 & 0.032 & 0.263 & 0.248 \\
    $[[1800,904]]$ & $C_{50}\rtimes C_2$ & 150 & {$\checkmark$} & 100 & 100 & $1.07\times 10^{45}$ & 0.044 & 3.017 & 1.386 \\
    $[[2016,1012]]$ & $C_{42}$ & 168 & {$\times$} & 42 & 42 & 42 & 0.049 & 0.383 & 0.427 \\
    $[[2304,1156]]$ & $C_{64}\rtimes C_2$ & 192 & {$\checkmark$} & 128 & 128 & $4.71\times 10^{57}$ & 0.065 & 4.830 & 2.949 \\
    $[[2880,1444]]$ & $C_{20}$ & 240 & {$\times$} & 20 & 20 & 20 & 0.085 & 0.659 & 0.429 \\
    $[[3456,1732]]$ & $C_{24}$ & 288 & {$\times$} & 24 & 24 & 24 & 0.119 & 1.009 & 0.736 \\
    $[[4608,2308]]$ & $C_{32}$ & 384 & {$\times$} & 32 & 32 & 32 & 0.196 & 1.543 & 1.809 \\
    $[[6912,3460]]$ & $C_{24}$ & 576 & {$\times$} & 24 & 24 & 24 & 0.430 & 3.710 & 3.871 \\
    $[[9216,4612]]$ & $C_{32}$ & 768 & {$\times$} & 32 & 32 & 32 & 0.863 & 8.516 & 10.216 \\
    \bottomrule
    \end{tabular}

%% file: data/css_search_orders.tex
\sisetup{group-separator={,}, group-minimum-digits=5}
\begin{tabular}{%
  l
  l
  S[table-format=2.0]
  S[table-format=4.0]
  S[table-format=1.3]
  S[table-format=1.3]
}
\toprule
{Family} & {Code} &
  \multicolumn{2}{c}{Group order} &
  \multicolumn{2}{c}{Time (s)} \\
\cmidrule(lr){3-4} \cmidrule(lr){5-6}
{} & {} & {Tanner graph} & {Code} & {Tanner graph} & {Heuristic total} \\
\midrule
QGPU & $[[24,8,3]]$ & 96 & 384 & 0.002 & 0.011 \\
QGPU & $[[40,8,5]]$ & 80 & 160 & 0.013 & 0.018 \\
Tanner & $[[36,8,4]]$ & 32 & 4608 & 0.002 & 0.010 \\
Tanner & $[[72,8]]$ & 8 & 96 & 0.009 & 0.018 \\
Tanner & $[[108,2]]$ & 3 & 24 & 0.012 & 0.031 \\
Tanner & $[[216,4]]$ & 6 & 18 & 0.011 & 0.082 \\
Tanner & $[[648,10]]$ & 1 & 2 & 0.018 & 0.580 \\
\bottomrule
\end{tabular}